%% file: main.tex
\documentclass[aps,prl,reprint,twocolumn,floatfix,superscriptaddress,amsmath,amssymb,amsfonts,nofootinbib,balancelastpage,longbibliography]{revtex4-2}

\usepackage{amsthm}
\usepackage{tikz}
\usepackage{hyperref}

\theoremstyle{definition}
\newtheorem{theorem}{Theorem}
\newtheorem{proposition}[theorem]{Proposition}

\newcommand{\id}{\mathrm{I}}
\newcommand{\ket}[1]{|#1\rangle}
\newcommand{\bra}[1]{\langle #1|}
\newcommand{\mel}[3]{\langle #1|#2|#3\rangle}
\newcommand{\spanof}{\operatorname{span}}
\newcommand{\ee}{\mathrm{e}}

\begin{document}

\title{Extensive Nonstabilizerness of Exact Infinite-Temperature Eigenstates}
\author{Dongheng Qian}
\affiliation{State Key Laboratory of Surface Physics and Department of Physics, Fudan University, Shanghai 200433, China}
\affiliation{Shanghai Research Center for Quantum Sciences, Shanghai 201315, China}
\affiliation{Shanghai Artificial Intelligence Laboratory, Shanghai 200232, China}
\author{Zhaochen Liu}
\email[]{zhaochen.liu@uni-wuerzburg.de}
\affiliation{Institut f\"ur Theoretische Physik und Astrophysik, Julius-Maximilians-Universit\"at W\"urzburg, Am Hubland, Campus S\"ud, 97074 W\"urzburg, Germany}
\affiliation{W\"urzburg--Dresden Cluster of Excellence ctd.qmat, 97074 W\"urzburg and 01062 Dresden, Germany}

\begin{abstract}
Eigenstates of nonintegrable many-body systems are expected to be locally thermal, but few such eigenstates are known in closed form. In a local two-body Hamiltonian of \(N\) spins, an argument based on the energy variance shows that every eigenstate has a four-spin marginal that differs from the maximally mixed state by at least order \(1/N\). We prove that an eigenstate of a nonintegrable model that approaches this limit must have extensive nonstabilizerness, with a stabilizer nullity proportional to \(N\). We then construct exact zero-energy eigenstates that reach this limit, with nearly maximal nullity and volume-law entanglement, by superposing Bell-pair products in which every spin has a different partner in each product. They are zero modes of every two-body Hamiltonian with certain symmetries, and generic such Hamiltonians are nonintegrable. Our results establish extensive nonstabilizerness as a necessary resource for infinite-temperature eigenstates of nonintegrable systems.
\end{abstract}

\maketitle

The eigenstate thermalization hypothesis (ETH) provides a central framework for understanding how isolated quantum many-body systems reach thermal equilibrium \cite{Deutsch1991,Srednicki1994,Rigol2008,DAlessio2016,Deutsch2018}. It asserts that individual eigenstates of nonintegrable Hamiltonians already look thermal on small subsystems, which explains the relaxation of local observables to their thermal values. However, thermal eigenstates are highly entangled \cite{VidmarRigol2017} and rarely admit a compact description, which makes a rigorous verification of the ETH challenging. Moreover, the exact eigenstates known in nonintegrable models are mostly quantum many-body scars, which violate the hypothesis \cite{ShiraishiMori2017,Bernien2017,Turner2018,Moudgalya2018,Serbyn2021,Moudgalya2022,Chandran2023}. A natural place to look for exact thermal eigenstates is infinite temperature, where the thermal state is maximally mixed and independent of the Hamiltonian. Since this state has zero energy for a traceless Hamiltonian, the candidates are zero-energy eigenstates (zero modes) that are nearly maximally mixed on small subsystems.

Recent constructions have produced exact zero modes of nonintegrable spin Hamiltonians that are maximally mixed on restricted sets of spins. Chiba and Yoneta paired each spin of a ring with its antipodal partner in a Bell pair \cite{ChibaYoneta2024,CaetanoKomatsu2022}. Every interval of up to half the ring then contains at most one spin of each pair and is therefore maximally mixed. Related zero modes built from antipodal pairs appear in a variety of spin models \cite{MestyanPozsgay2025,Mohapatra2025,Mukherjee2026,IvanovMotrunich2025}. Nevertheless, in all these states the two spins of an antipodal pair are strongly correlated and therefore far from maximally mixed. Hokkyo further constructed a stabilizer zero mode that is maximally mixed on every set of three spins, including widely separated ones \cite{Hokkyo2026}. However, every stabilizer zero mode of a two-body Hamiltonian deviates from maximal mixing by an amount of order one on some set of four spins \cite{Hokkyo2026}. This result suggests that approaching maximal mixing on every set of four spins requires nonstabilizerness, or magic, which distinguishes a state from the efficiently simulable stabilizer states \cite{Hokkyo2026,BravyiKitaev2005,Veitch2014}.

\begin{figure}[t]
\centering
\input{nullity_schematic}
\caption{Schematic constraints on eigenstates of two-body Hamiltonians of \(N\) spins, with \(\epsilon_4\) defined in Eq.~\eqref{eq:epsilon}, on a logarithmic scale. The variance bound of Eq.~\eqref{eq:variance} excludes the gray band for local Hamiltonians, Theorem~\ref{thm:log} the gray triangle for every two-body Hamiltonian, and Theorem~\ref{thm:linear} the blue region for local nonintegrable Hamiltonians. The black dot marks stabilizer eigenstates, and the red dot our zero modes of nonintegrable Hamiltonians.}
\label{fig:constraints}
\end{figure}
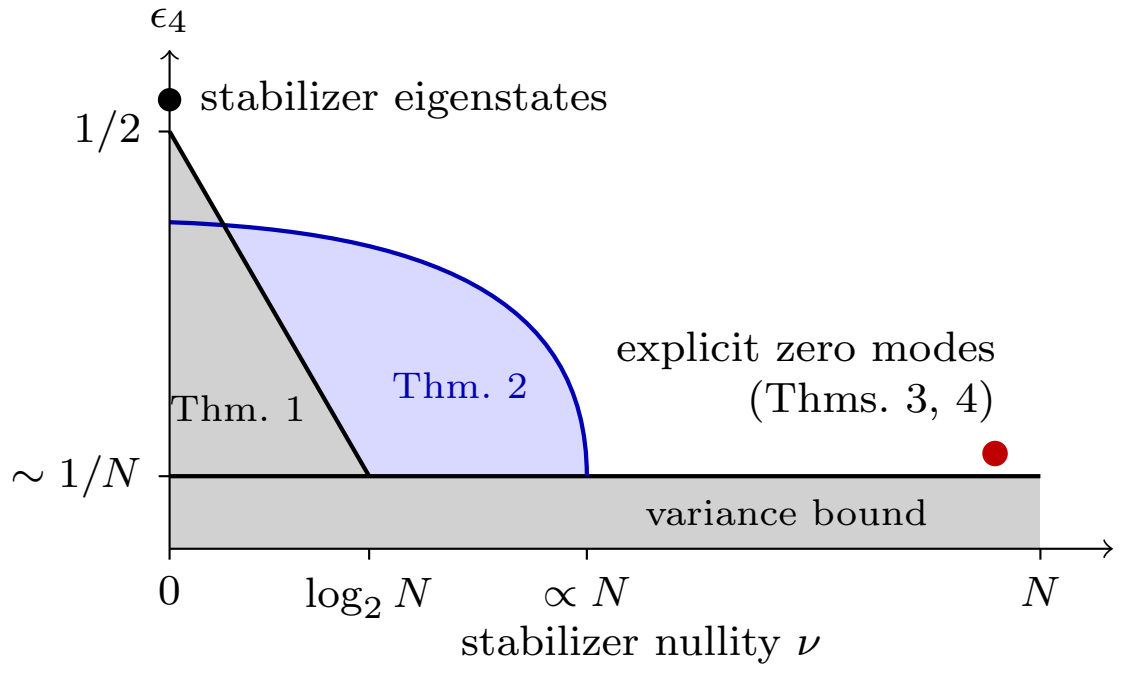

Motivated by these developments, we ask in this Letter how closely an exact eigenstate of a nonintegrable Hamiltonian can approach infinite temperature on every set of a few spins, and how much nonstabilizerness it needs to do so. Answering these questions would identify the minimal resources of exact thermal eigenstates and, at the same time, provide analytically controlled examples against which the ETH can be examined.

Figure~\ref{fig:constraints} summarizes our results in the plane of the stabilizer nullity \(\nu\) \cite{Beverland2020} and the four-spin error \(\epsilon_4\), the largest trace distance between a marginal on at most four spins and the maximally mixed state. For two-body interactions, the vanishing energy variance of an eigenstate constrains its four-spin correlations \cite{Haselgrove2003}. For local interactions, \(\epsilon_4\) can therefore at best decrease as \(1/N\) with the number \(N\) of spins. We show that approaching this limit costs nonstabilizerness. Every eigenstate of a two-body Hamiltonian needs a nullity that grows logarithmically as \(\epsilon_4\) decreases, which for stabilizer states recovers the obstruction of Hokkyo. In nonintegrable local Hamiltonians, any \(\epsilon_4\) below a constant already requires a nullity proportional to \(N\). This cost originates from the eigenstate condition, since stabilizer states of quantum error-correcting codes can be maximally mixed on every set of four spins \cite{Scott2004,Goyeneche2014,Arnaud2013,Feng2017}.

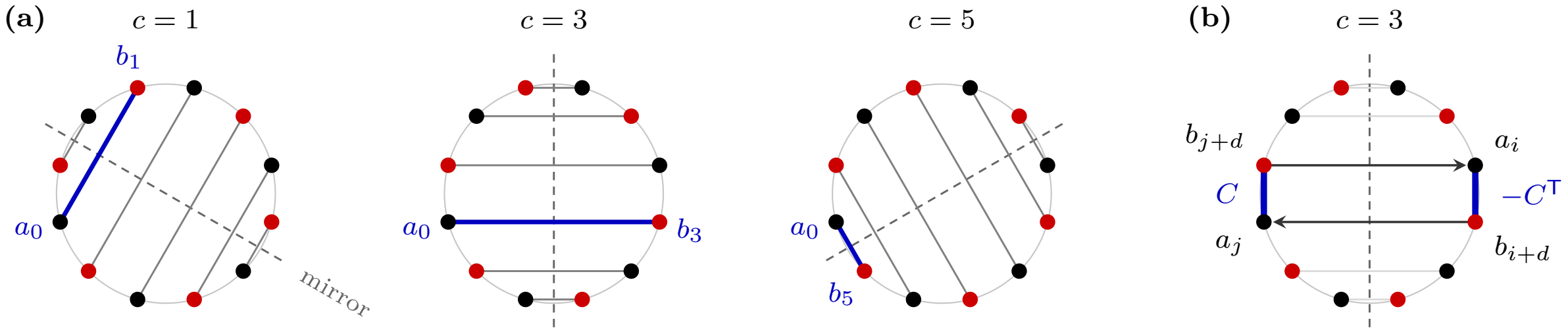
\begin{figure*}[t]
\centering
\input{matching_schematic}
\caption{Mirror pairings on a ring of \(N=12\) spins. Black and red dots are the spins of sublattices \(a\) and \(b\). Gray lines are Bell pairs, which join mirror images about the dashed axis. (a) The three products \(\ket{\Phi_c}\). As the blue lines show, \(a_0\) has a different partner in each product, as does every other spin. (b) Two \(a\)--\(b\) bonds (blue), here with offset \(d=0\), that are mirror images in the product with center \(c\). Their coefficient matrices \(C\) and \(-C^{\mathsf T}\) [Eqs.~\eqref{eq:parent} and~\eqref{eq:rungs}] differ by a transpose and a sign. Moving their operators on sublattice \(b\) to the Bell partners (arrows) puts both bonds on \(a_j\) and \(a_i\), with the roles of the two sites exchanged, so that they cancel.}

\label{fig:matching}
\end{figure*}

Guided by this requirement, we construct exact zero modes by superposing Bell-pair products, each of which pairs every spin with its mirror image about a different center, as shown in Fig.~\ref{fig:matching}(a). Unlike in the antipodal states, every spin changes its partner from one product to the next. These states reach \(\epsilon_4=\Theta(1/N)\) with nullity close to \(N\). Their local parent Hamiltonians are fixed by a set of symmetries, including a spectral reflection, and generic ones are nonintegrable. Our results thus identify extensive nonstabilizerness as an indispensable resource for exact eigenstates that look thermal on every small set of spins.

\textit{Optimal scale of thermal zero modes.}---We consider a nonzero traceless two-body Hamiltonian \(H=\sum_{\mu=1}^{M_H}\lambda_\mu P_\mu\), where the \(P_\mu\) are distinct Pauli strings of weight one or two and the \(\lambda_\mu\) are nonzero real coefficients. We quantify the deviation of a state from infinite temperature on sets of at most \(k\) spins by the \(k\)-spin error
\begin{equation}
 \epsilon_k=\max_{1\le|A|\le k}D(\rho_A,\id_A/2^{|A|}),\qquad D(\rho,\sigma)=\tfrac12\|\rho-\sigma\|_1 ,
 \label{eq:epsilon}
\end{equation}
where \(\rho_A\) is the reduced density matrix of an arbitrary set \(A\), which may contain spins far apart. A family of states is thermal at infinite temperature if \(\epsilon_k\to0\) as \(N\to\infty\) for every fixed \(k\). In a zero mode, the energy variance vanishes,
\begin{equation}
 0=\langle H^2\rangle=\sum_\mu\lambda_\mu^2+\sum_{\mu\ne\eta}\lambda_\mu\lambda_\eta\langle P_\mu P_\eta\rangle ,
\end{equation}
whereas \(\langle H^2\rangle=\sum_\mu\lambda_\mu^2>0\) in the maximally mixed state. Since each product \(P_\mu P_\eta\) with \(\mu\ne\eta\) is, up to a phase, a nonidentity Pauli string supported on at most four spins, its expectation value is bounded by \(|\langle P_\mu P_\eta\rangle|\le2\epsilon_4\). The off-diagonal terms can therefore cancel the diagonal sum only if \cite{SM}
\begin{equation}
 \epsilon_4\ge\frac{1}{2(M_H-1)} .
 \label{eq:variance}
\end{equation}
Moreover, the same argument applied to \(H-E\) gives \(\epsilon_4\ge1/(2M_H)\) for every eigenstate \cite{SM}. For local Hamiltonians, whose terms have finite range, each spin interacts with a bounded number of others. Hence \(M_H=O(N)\), and \(\epsilon_4\) can at best decrease as \(1/N\). We refer to this optimal scale as the variance scale. The number four reflects the two-body nature of the interactions. For \(k\)-body interactions, the same argument constrains sets of \(2k\) spins, as do the bounds below, which likewise rest on products of two terms of \(H\). Without energy conservation no such limit exists, and exact Floquet eigenstates of Clifford circuits can be exponentially close to infinite temperature on every set of a few qubits \cite{IppolitiLong2026,Tsuji2026}.

\textit{Extensive nonstabilizerness.}---Typical states, which look maximally mixed on every small subsystem \cite{Page1993,Popescu2006,Goldstein2006}, carry a nearly maximal amount of nonstabilizerness \cite{Turkeshi2025}. To quantify how much of it an exact eigenstate needs, we use the stabilizer nullity \cite{Beverland2020}. For a normalized state \(\ket\psi\), the signed Pauli strings \(\pm P\) that leave \(\ket\psi\) invariant form its stabilizer group \(\mathcal G_\psi\). This group is abelian and has order \(2^{N-\nu}\), which defines the stabilizer nullity \(\nu\), with \(0\le\nu\le N\). The nullity vanishes for stabilizer states and equals \(N\) for a generic state. Since nonstabilizerness is the resource that quantum computation needs beyond stabilizer operations \cite{BravyiKitaev2005,Veitch2014}, \(\nu\) has a direct operational meaning. It cannot increase under stabilizer operations and equals one for the magic state \(\ket T\). Preparing \(\ket\psi\) with stabilizer operations therefore consumes at least \(\nu\) copies of \(\ket T\) \cite{Beverland2020}. Our first result relates \(\nu\) to the four-spin error of an arbitrary eigenstate.

\begin{theorem}
\label{thm:log}
Every eigenstate of a nonzero traceless two-body Hamiltonian satisfies
\begin{equation}
 \epsilon_4\ge2^{-(\nu+1)} .
 \label{eq:log}
\end{equation}
\end{theorem}

\begin{proof}[Proof sketch]
Let \(H\ket\psi=E\ket\psi\). Grouping the terms of \(H-E\) into syndrome classes according to the elements of \(\mathcal G_\psi\) with which they anticommute, analogous to error syndromes in a stabilizer code \cite{Calderbank1998}, splits the eigenvalue equation into one equation per class. Each class contains at least \(1+1/(2\epsilon_4)\) vectors \(P_\mu\ket\psi\), which are nearly orthogonal and add up to zero within a joint eigenspace of \(\mathcal G_\psi\) of dimension \(2^\nu\). This requires \(2^\nu\ge1/(2\epsilon_4)\).
\end{proof}

Theorem~\ref{thm:log} refines the variance argument by taking the stabilizer group of the eigenstate into account. At \(\nu=0\), it gives \(\epsilon_4\ge1/2\) for every stabilizer eigenstate, which recovers Hokkyo's obstruction for stabilizer zero modes~\cite{Hokkyo2026} and extends it to all energies. At the variance scale \(\epsilon_4\sim1/N\), Theorem~\ref{thm:log} requires a nullity \(\nu\ge\log_2N-O(1)\) for every two-body Hamiltonian, regardless of locality.

For local nonintegrable Hamiltonians \cite{Shiraishi2019,Chiba2024,Shiraishi2024,ParkLee2025,Shiraishi2025,ChibaYoneta2024,Sanatani2026,ShiraishiTasaki2026,SM}, the requirement becomes much stronger. We call \(H\) nonintegrable when its only conserved sums of local densities are combinations of \(\id\) and \(H\). Such an \(H\) has no term that commutes with \(H\), since such a term would itself be an additional local conserved quantity.

\begin{theorem}
\label{thm:linear}
Let \(H\) be a traceless two-body Hamiltonian in which no term commutes with \(H\) and each term anticommutes with at most \(\Delta_H\) other terms. Every eigenstate satisfies
\begin{equation}
 \nu\ge\frac{M_H}{2\Delta_H}-\frac{2(M_H+1)\epsilon_4}{1+2\epsilon_4} .
 \label{eq:linear}
\end{equation}
In particular, if \(H\) acts on every spin, every eigenstate with \(\epsilon_4\le1/(8\Delta_H)\) satisfies \(\nu\ge(N-2)/(8\Delta_H)\).
\end{theorem}

\begin{proof}[Proof sketch]
Consider the binary matrix \(\mathcal A\) that records which pairs of terms of \(H\) anticommute. Since every term anticommutes with at least one and at most \(\Delta_H\) other terms, \(\mathcal A\) has rank at least \(M_H/\Delta_H\). On the other hand, when \(\epsilon_4\) is small, every syndrome class is large, so there are at most about \(2\epsilon_4M_H\) classes. Two terms in one class differ by a Pauli string that commutes with all of \(\mathcal G_\psi\), analogous to a logical operator of a code with \(\nu\) logical qubits, so that \(\operatorname{rank}\mathcal A\) is at most \(2\nu\) plus twice the number of classes. Comparing the two bounds gives Eq.~\eqref{eq:linear}.
\end{proof}

For a local \(H\) that acts on every spin, \(M_H\) is proportional to \(N\) and \(\Delta_H\) is bounded. An eigenstate at the variance scale \(\epsilon_4\sim1/N\) therefore has \(\nu\ge M_H/(2\Delta_H)-O(1)\), which is proportional to \(N\). As a function of \(\epsilon_4\), the right side of Eq.~\eqref{eq:linear} yields the blue boundary in Fig.~\ref{fig:constraints}. This requirement sets in at four spins. Hokkyo's stabilizer zero mode, which is maximally mixed on every set of three spins, is an eigenstate of a local Hamiltonian in which no term commutes with \(H\) \cite{SM}. Within the same class of Hamiltonians, eigenstates can therefore be maximally mixed on every set of three spins with \(\nu=0\), whereas four-spin errors at the variance scale require \(\nu\) proportional to \(N\). Extensive non-Clifford resources were previously shown to be necessary for the low-energy states of certain local Hamiltonians \cite{Coble2023} and for circuits that reproduce quantum chaos \cite{Leone2021}. Theorem~\ref{thm:linear} establishes an analogous requirement for exact eigenstates.

\textit{Construction of thermal zero modes.}---Theorem~\ref{thm:linear} shows that a zero mode of a local nonintegrable Hamiltonian at the variance scale must carry extensive nonstabilizerness. A natural way to generate it is to superpose stabilizer states with different stabilizer groups. Building on the antipodal zero modes, which are products of Bell pairs, we superpose Bell-pair products in which every spin changes its partner from one product to the next. Such products share few stabilizers. Each Bell pair occurs in only one of them, and its correlations are therefore diluted in the superposition.

Specifically, we consider a ring of \(N=2m\) spins grouped into \(m\) cells, with cell \(j\) holding the sites \(a_j=2j\) and \(b_j=2j+1\), which form sublattices \(a\) and \(b\), respectively. We use \(n\) centers spaced by an even number \(h\) of sites, starting from an odd \(c_0\), and take \(m=hn\) with \(n\) odd. The \(n\) products
\begin{equation}
 \ket{\Phi_c}=\bigotimes_{j=0}^{m-1}\ket{\Phi^+}_{a_j,b_{c-j}},
 \label{eq:branch}
\end{equation}
with \(\ket{\Phi^+}=(\ket{00}+\ket{11})/\sqrt2\) and centers \(c\in\{c_r=c_0+hr:0\le r<n\}\), pair each spin with its mirror image about the bond between sites \(c\) and \(c+1\), as illustrated in Fig.~\ref{fig:matching}(a) for \(h=2\) and \(n=3\). These products are periodic versions of the rainbow states, known as volume-law ground states of inhomogeneous open chains \cite{Vitagliano2010,Ramirez2014,Ramirez2015}. Since \(a_j\) is paired with \(b_{c-j}\), different centers give \(a_j\) different partners, and no pair occurs in two products.

Our zero modes are superpositions of these products. Let \(T\) translate the ring by one cell, and let \(G_{\rm e}\) and \(G_{\rm o}\) be the \(Z\) parities of the spins in even and odd cells. We choose superpositions with definite eigenvalues of \(T^h\), \(G_{\rm e}\), and \(G_{\rm o}\), which will be symmetries of the parent Hamiltonians. Each \(\ket{\Phi_c}\) satisfies \(G_{\rm e}G_{\rm o}\ket{\Phi_c}=\ket{\Phi_c}\). Since \(c\) is odd, \(G_{\rm e}\) acts with \(Z\) on exactly one spin of each pair and turns \(\ket{\Phi^+}\) into \(\ket{\Phi^-}=(\ket{00}-\ket{11})/\sqrt2\). For \(g=\pm1\), the projected products \(\ket{\Phi_{c,g}}=(\ket{\Phi_c}+gG_{\rm e}\ket{\Phi_c})/\sqrt2\) thus have \(G_{\rm e}=G_{\rm o}=g\), and their Fourier sums
\begin{equation}
 \ket{\psi_{\ell,g}}=\mathcal N_{\ell,g}^{-1/2}\sum_{r=0}^{n-1}\ee^{-2\pi i\ell r/n}\ket{\Phi_{c_r,g}},\qquad0\le\ell<n ,
 \label{eq:states}
\end{equation}
are eigenstates of \(T^h\) with eigenvalue \(\ee^{4\pi i\ell/n}\), where \(\mathcal N_{\ell,g}\) is the squared norm of the sum. For fixed \(h\), \(c_0\), \(\ell\), and \(g\) and increasing the odd integer \(n\), Eq.~\eqref{eq:states} defines a family of states on rings of \(N=2hn\) spins. The results below hold uniformly in \(\ell\) and \(g\).

\begin{theorem}
\label{thm:ring}
Fix \(h\) and \(c_0\). For \(0\le\ell<n\), \(g=\pm1\), and all sufficiently large \(n\), the states \(\ket{\psi_{\ell,g}}\) satisfy the following.

(a) The stabilizer nullity is \(\nu=N-2h\).

(b) \(\epsilon_1=0\), \(\epsilon_2\) and \(\epsilon_3\) both equal \(1/(2n)+O(n2^{-m/2})\), and \(\epsilon_k\le k^2/(4n)+O(2^kn2^{-m/2})\) for every fixed \(k\ge2\), so that \(\epsilon_k=\Theta(1/N)\).
\end{theorem}

\begin{proof}[Proof sketch]
We call the projected products \(\ket{\Phi_{c,g}}\) branches. Overlaying two different mirror pairings produces closed loops through at least four spins. As in the loop rule for overlaps of valence-bond states \cite{BeachSandvik2006}, every Pauli string then has matrix elements of modulus \(O(2^{-m/2})\) between different branches. Up to exponentially small corrections, every Pauli expectation value in \(\ket{\psi_{\ell,g}}\) is therefore the average of its values in the \(n\) branches. (a) A Pauli string with expectation value \(\pm1\) must then stabilize every branch, and the branches share only \(2^{2h}\) stabilizers. (b) A set of \(k\) spins contains at most \(k^2/4\) pairs \((a_i,b_j)\), each of which is a Bell pair in only one branch. The set thus sees Bell correlations in at most \(k^2/4\) branches of weight \(1/n\) and is maximally mixed in all others.
\end{proof}

Theorem~\ref{thm:ring} places these states at the red dot in Fig.~\ref{fig:constraints}. Their four-spin error decreases as \(1/N\), the optimal scale allowed by the energy variance, and their nullity \(N-2h\) is close to its maximal value \(N\). Moreover, part (b) is a special case of a more general result. Theorem~\ref{thm:marginals} in the End Matter shows that every superposition of Bell-pair products in which no two products share a Bell pair has a few-spin error of the order of its largest product weight. Our states are the case of \(n\) products with equal weights \(1/n\). The thermal character of these states is not restricted to a few spins. Even subsets of up to \(\sqrt N\) spins approach infinite temperature, and the half-chain entanglement entropy obeys a volume law \cite{SM}.

\textit{Nonintegrable parent Hamiltonians.}---We now show that these states are exact zero modes of nonintegrable Hamiltonians. Instead of starting from a given model, we determine all local Hamiltonians that annihilate them, which we call their local parents.
% Commented out 2026-12-02: PRX-length context (from the collaborator's PRX polish), not needed in the Letter.
% Finding all local Hamiltonians that annihilate a given state is a parent-Hamiltonian problem, familiar from matrix product states \cite{Fannes1992,PerezGarcia2007} and from reconstructing a Hamiltonian from a single eigenstate \cite{Chen2012,QiRanard2019,ChertkovClark2018,GarrisonGrover2018}, and addressed for single antipodal products \cite[Theorem~1]{ChibaYoneta2024} and single stabilizer states \cite[Proposition~3]{Hokkyo2026}\cite{Dooley2026}. We solve it for superpositions of mirror-pair products.
These local parents are fixed by symmetries. In addition to \(T^h\), \(G_{\rm e}\), and \(G_{\rm o}\), these include the antiunitary operator \(\Xi=\mathcal P_{c_0}\mathcal K\), where \(\mathcal K\) is complex conjugation in the \(Z\) basis and \(\mathcal P_{c_0}\) exchanges the two spins of every Bell pair of \(\ket{\Phi_{c_0}}\). We define the class \(\mathcal S\) of traceless Hamiltonians with one- and two-spin terms of range at most \(R\) cells that commute with \(T^h\), \(G_{\rm e}\), and \(G_{\rm o}\) and satisfy \(\Xi H\Xi^{-1}=-H\). The last condition is a spectral reflection, which maps every eigenstate at energy \(E\) to one at \(-E\) \cite{SchecterIadecola2018}.

\begin{theorem}
\label{thm:zeromodes}
Fix \(h\), \(c_0\), and \(n\) with \(m>2R\). Every member of \(\mathcal S\) has all \(2n\) states \(\ket{\psi_{\ell,g}}\) of Eq.~\eqref{eq:states} as zero modes. Conversely, for sufficiently large \(n\), let \(H\) have one- and two-spin terms of range at most \(R\), with arbitrary position dependence, and commute with \(G_{\rm e}\) and \(G_{\rm o}\). If \(H\) annihilates a superposition in which every \(\ket{\Phi_c}\) appears, then \(H\) is invariant under \(T^h\) and odd under \(\Xi\). Moreover, for \(R\ge2\) and almost every choice of the couplings of \(\mathcal S\), fixed once for all sizes, the resulting Hamiltonians are nonintegrable.
\end{theorem}

Members of \(\mathcal S\) annihilate every product \(\ket{\Phi_c}\) through a cancellation between mirror images. An operator \(O\) on sublattice \(b\) can be moved to its Bell partner, where it becomes \(O^{\mathsf T}\). After this move, a term and its mirror image act on the same spins, and the symmetries give them opposite signs, so that they cancel, as illustrated in Fig.~\ref{fig:matching}(b). Appendix C gives the general form of the local parents and sketches the proof of Theorem~\ref{thm:zeromodes}. A simple member places an \(XYZ\) chain with next-nearest-neighbor bonds in a field on each sublattice, with opposite signs, and couples them by bonds between the sublattices [Eq.~\eqref{eq:example}].

By Theorem~\ref{thm:zeromodes}, every coupling allowed by the symmetries of \(\mathcal S\) can be varied independently without destroying the zero modes. No tuning is needed beyond these symmetries. Generic members of \(\mathcal S\) are nonintegrable and therefore satisfy the hypothesis of Theorem~\ref{thm:linear}. The explicit states thus combine extensive nullity and the optimal four-spin error with nonintegrable parents.
% Theorem~\ref{thm:zeromodes} has two immediate consequences. First, every coupling allowed by the symmetries of \(\mathcal S\) can be varied independently without destroying the zero modes, so that no tuning is needed beyond these symmetries. Second, generic members of \(\mathcal S\) are nonintegrable and therefore satisfy the hypothesis of Theorem~\ref{thm:linear}. The explicit states thus combine extensive nullity and the optimal four-spin error with nonintegrable parents.

We next examine how many other zero modes share the quantum numbers of \(\ket{\psi_{\ell,g}}\). Within the symmetry sector of each state, the spectral reflection pairs the energies \(E\) and \(-E\). Since the sector dimensions are even, each \(\ket{\psi_{\ell,g}}\) has at least one partner zero mode in its sector \cite{SM}. Exact rank computations in modular arithmetic \cite{Wiedemann1986} at \(N=12\) and \(20\), with random integer couplings, find no further zero modes in these sectors, consistent with findings for related models \cite{ChibaYoneta2024,Buijsman2022}. We therefore expect that, for generic couplings, the explicit states are, up to this partner, the only zero modes with their quantum numbers. Their thermal marginals are then a property of essentially unique eigenstates rather than of a choice within a large degenerate subspace \cite{Karle2021}.

\textit{Discussion.}---Our results have two implications. First, thermal behavior on small subsystems does not preclude efficient classical simulation. The extensive nullity of our zero modes makes them costly to prepare with stabilizer operations, yet they are superpositions of only \(2n\) stabilizer states despite their volume-law entanglement. Their amplitudes, overlaps, and Pauli expectation values can therefore be computed classically in time polynomial in \(N\) \cite{BravyiGosset2016,Bravyi2019}. They thus provide exact eigenstates of nonintegrable Hamiltonians on which the ETH can be examined at system sizes far beyond exact diagonalization. Second, the idea of superposing Bell-pair products with changing partners applies beyond our construction. Whenever a translation-invariant Hamiltonian has a Bell-pair product as a zero mode whose translates pair every spin with a different partner, the equal-weight superposition of these translates is again a zero mode and, by Theorem~\ref{thm:marginals}, reaches \(\epsilon_4=\Theta(1/N)\). Known zero modes of the transverse-field \(XY\) chain \cite{AntipinSengupta2026} and of a two-dimensional \(XY\) lattice \cite{Mohapatra2025} are of this type \cite{SM}.

Our work also suggests several directions for future investigation. First, Theorem~\ref{thm:linear} requires a nullity proportional to \(N\), whereas our states have the nearly maximal nullity \(N-2h\). Whether zero modes at the variance scale can have a smaller coefficient, and hence what the optimal coefficient of the extensive bound is, remains to be determined. Similarly, our states are superpositions of \(2n\) stabilizer states, and the minimal number of stabilizer states needed to reach the variance scale is unknown. Second, for local Hamiltonians to which Theorem~\ref{thm:linear} does not apply, it remains open whether a zero mode at the variance scale can have only logarithmic nullity. This would require all but \(O(\log N)\) Pauli terms of \(H\) to commute with \(H\) \cite{SM}, and such nearly commuting Hamiltonians are known to have eigenbases of low nullity \cite{Gu2024}. Finally, it would be interesting to derive analogous bounds for continuous measures of nonstabilizerness, such as the stabilizer R\'enyi entropy \cite{Leone2022}.

\begin{acknowledgments}
Z.~L. is supported by the Deutsche Forschungsgemeinschaft (DFG, German
Research Foundation) through Project-ID 258499086 -- SFB 1170 and through the
W\"urzburg--Dresden Cluster of Excellence on Complexity, Topology and Dynamics
in Quantum Matter -- ctd.qmat, Project-ID 390858490 -- EXC 2147. We acknowledge the use of GPT-6.2 (OpenAI), Claude Opus 5.5, and Claude Fable 5.2 (Anthropic) to assist with the mathematical proofs and with preparing the draft and figures. The authors verified all proofs and take full responsibility for the content of this Letter.
\end{acknowledgments}

%\bibliography{references_prl}


\section*{End Matter}

\setcounter{equation}{0}
\renewcommand{\theequation}{A\arabic{equation}}
\textit{Appendix A: Proofs of Theorems~\ref{thm:log} and~\ref{thm:linear}.}---We sketch the proofs, which the Supplemental Material gives in full \cite{SM}. Encode a Pauli string, up to phase, by a binary vector of length \(2N\) that records its \(X\) and \(Z\) factors, so that commutation is measured by a symplectic form \(\omega\), with \(\omega=1\) for anticommuting strings. The labels of \(\mathcal G_\psi\) form an \((N-\nu)\)-dimensional subspace on which \(\omega\) vanishes, and the joint eigenspaces of \(\mathcal G_\psi\) have dimension \(2^\nu\). For an eigenstate \(H\ket\psi=E\ket\psi\), write \(H-E\) as a sum of terms \(\lambda'_\mu P_\mu\), with the identity included when its coefficient is nonzero. The syndrome of a term records the elements of \(\mathcal G_\psi\) with which it anticommutes, and terms with equal syndromes form a syndrome class. Since every element of \(\mathcal G_\psi\) maps \(P_\mu\ket\psi\) to \(\pm P_\mu\ket\psi\), with the sign set by the syndrome, the vectors \(P_\mu\ket\psi\) of different classes are orthogonal, and those of one class lie in one joint eigenspace. The equation \((H-E)\ket\psi=0\) therefore holds class by class. Applied to the vanishing norm of the sum over one class, the variance argument shows that every class has \(t\ge1+1/(2\epsilon_4)\) members.

For Theorem~\ref{thm:log}, put \(x=2\epsilon_4\), which we may take to be less than one, and let \(\mathcal M\) be the Gram matrix of the \(t\) vectors of one class. Its rank is at most \(2^\nu\), its trace is \(t\), and its off-diagonal entries have modulus at most \(x\). The Cauchy--Schwarz inequality for its nonzero eigenvalues gives
\begin{equation}
 2^\nu\ge\operatorname{rank}\mathcal M\ge\frac{(\operatorname{Tr}\mathcal M)^2}{\operatorname{Tr}\mathcal M^2}\ge\frac{t}{1+(t-1)x^2}\ge\frac1x ,
\end{equation}
where the last step uses that \(t/[1+(t-1)x^2]\) increases with \(t\) and that \(t\ge1+1/x\). A regular simplex of \(2^\nu+1\) unit vectors in \(\mathbb C^{2^\nu}\), which sums to zero and has pairwise overlaps of modulus \(2^{-\nu}\), shows that the overlaps and the rank alone cannot give a stronger bound. At \(\nu=0\), the argument is related to the earlier observation that graph states are not nondegenerate ground states of two-body Hamiltonians \cite{VandenNest2008}.

For Theorem~\ref{thm:linear}, let \(\mathcal A\) be the binary matrix with \(\mathcal A_{\mu\mu'}=1\) when the Pauli terms \(P_\mu\) and \(P_{\mu'}\) anticommute. The labels of two terms in one class differ by a label that commutes with all of \(\mathcal G_\psi\), and on such labels \(\omega\) has rank \(2\nu\). Hence \(\operatorname{rank}\mathcal A\le2\nu+2\Gamma\) over the binary field, where \(\Gamma\le2(M_H+1)\epsilon_4/(1+2\epsilon_4)\) is the number of classes. If no term commutes with \(H\), the matrix \(\mathcal A\) has no zero row, and since each row has at most \(\Delta_H\) nonzero entries, \(\operatorname{rank}\mathcal A\ge M_H/\Delta_H\). Together, \(M_H\le2\Delta_H(\nu+\Gamma)\), which gives Eq.~\eqref{eq:linear}. For \(\epsilon_4\le1/(8\Delta_H)\), Eq.~\eqref{eq:linear} gives \(\nu\ge(M_H-1)/(4\Delta_H)\), and \(M_H\ge N/2\) when every spin is acted on, which proves the second statement of Theorem~\ref{thm:linear}. For a zero mode at the variance scale, Eq.~\eqref{eq:variance} already gives \(M_H\) proportional to \(N\), so the extensive bound holds without assuming that \(H\) acts on every spin \cite{SM}.

\setcounter{equation}{0}
\renewcommand{\theequation}{B\arabic{equation}}
\setcounter{theorem}{0}
\renewcommand{\thetheorem}{B\arabic{theorem}}
\textit{Appendix B: Marginals of superpositions with changing partners.}---The marginal bounds of Theorem~\ref{thm:ring} follow from a general statement. Split \(N=2m\) spins into two sets \(\{a_j\}\) and \(\{b_j\}\) of \(m\) spins each, and take \(n\) matchings \(\pi_r\) that pair \(a_j\) with \(b_{\pi_r(j)}\) and share no pair. The branch \(\ket{B_r}\) places a Bell pair \((\id\otimes U_{r,j})\ket{\Phi^+}\) on each pair \((a_j,b_{\pi_r(j)})\), with single-spin unitaries \(U_{r,j}\). For \(\ket\psi\propto\sum_r\alpha_r\ket{B_r}\) with weights \(w_r=|\alpha_r|^2\), \(\sum_rw_r=1\), and largest weight \(w_*=\max_rw_r\), the following holds.

\begin{theorem}
\label{thm:marginals}
Let \(\eta=(n-1)2^{-m/2}<1\). For all amplitudes and every \(k\ge2\),
\begin{equation}
 \frac{3w_*}{4}-\frac{4\eta}{1-\eta}\le\epsilon_k\le\frac{k^2}{4}\,w_*+\frac{2^k\eta}{1-\eta} .
 \label{eq:marginals}
\end{equation}
\end{theorem}

The matrix element \(\mel{B_r}{P}{B_s}\) of a Pauli string \(P\) is \(2^{-m}\) times a product over the cycles of the permutation \(\pi_r^{-1}\pi_s\), in which each cycle contributes a factor of modulus at most two. For \(r\ne s\) the permutation has no fixed point, so it has at most \(m/2\) cycles, which gives \(|\mel{B_r}{P}{B_s}|\le2^{-m/2}\). Hence the marginals of \(\ket\psi\) differ from those of the mixture \(\sum_rw_r\ket{B_r}\!\bra{B_r}\) by at most \(2^{|A|}\eta/(1-\eta)\) in trace distance. In the mixture, a set of \(k\) spins contains at most \(k^2/4\) pairs of the form \((a_j,b_{j'})\), each occurring in at most one branch, while all other branches are maximally mixed on the set. The lower bound comes from a single Bell pair of the heaviest branch. For the projected products of Eq.~\eqref{eq:states}, the pair marginal \((\id+ZZ)/4\), the average of \(\ket{\Phi^+}\) and \(\ket{\Phi^-}\), replaces the pure Bell state, which changes the lower bound to \(w_*/2\) and gives Theorem~\ref{thm:ring}(b) with \(w_*=1/n\) \cite{SM}.

\setcounter{equation}{0}
\renewcommand{\theequation}{C\arabic{equation}}
\setcounter{theorem}{0}
\renewcommand{\thetheorem}{C\arabic{theorem}}
\textit{Appendix C: Local parents and the symmetry class.}---We state the parent rule and the properties of the class \(\mathcal S\) in precise form and sketch their proofs \cite{SM}.

\begin{theorem}
\label{thm:parent}
Fix \(h\), \(c_0\), and a range \(R\), and let \(n\) be sufficiently large. A traceless Hamiltonian with one- and two-spin terms of range at most \(R\) cells, with arbitrary position dependence, annihilates a superposition of the products \(\ket{\Phi_c}\) with nonzero amplitudes if and only if
\begin{equation}
 H=K_a-(\mathcal F_{c_0}K^{\mathsf T}\mathcal F_{c_0}^{-1})_b
 +\sum_{j,d,\beta,\beta'}C_{d,j\bmod h}^{\beta\beta'}\sigma^\beta_{a_j}(\sigma^{\beta'})^{\mathsf T}_{b_{j+d}} .
 \label{eq:parent}
\end{equation}
Here \(K\) is a traceless Hamiltonian on one sublattice, of period \(h\) and range at most \(R\), the subscripts place it on sublattice \(a\) or \(b\), and \(\mathcal F_c\) reflects cells by \(j\mapsto c-j\). The \(\sigma^\beta\) with \(\beta\in\{x,y,z\}\) are the Pauli matrices, the offsets satisfy \(|d|\le R\), and the real \(3\times3\) coefficient matrices obey
\begin{equation}
 C_{d,\kappa_d(s)}=-C_{d,s}^{\mathsf T},\qquad \kappa_d(s)=c_0-d-s\bmod h ,
 \label{eq:rungs}
\end{equation}
with \(C_{d,s}=0\) whenever \(\kappa_d(s)=s\). Every such \(H\) annihilates each \(\ket{\Phi_c}\).
\end{theorem}

The first two terms of Eq.~\eqref{eq:parent} relate the two sublattices in the same way as the two halves of the rainbow-scar Hamiltonians of Langlett \textit{et al.} \cite{Langlett2022}. The map \(\kappa_d\) pairs the residues of two bonds with offset \(d\) whose operators land on the same two sites of sublattice \(a\) after the move through the Bell pairs, as in Fig.~\ref{fig:matching}(b). A bond paired with itself would land on a single site and must vanish. For the converse direction, \(H\ket{\Phi_c}\) lies in the span of the \(O(m)\) vectors \(P\ket{\Phi_c}\), where \(P\) is a Pauli string of weight at most two and range at most \(R\). These vectors are orthogonal or parallel for one center and have overlaps of at most \(2^{-m/2}\) between different centers. For large \(n\), the spans for different centers are therefore linearly independent, and a superposition with nonzero amplitudes is annihilated only if every \(\ket{\Phi_c}\) is. Because \(\ket{\Phi_c}\) is maximally entangled between the sublattices, \(H\ket{\Phi_c}=0\) requires the operator obtained by moving all terms to sublattice \(a\) to vanish. For large \(n\), each term has centers at which only its mirror image lands on the same sites. The two must cancel at these centers, which differ by multiples of \(h\), and this gives Eqs.~\eqref{eq:parent} and~\eqref{eq:rungs}.

% The first two terms of Eq.~\eqref{eq:parent} relate the two sublattices in the same way as the two halves of the rainbow-scar Hamiltonians of Langlett \textit{et al.} \cite{Langlett2022}. The map \(\kappa_d\) pairs the residues of two bonds with offset \(d\) whose operators land on the same two sites of sublattice \(a\) after the move through the Bell pairs, as in Fig.~\ref{fig:matching}(b). A bond paired with itself would land on a single site and must vanish.

\begin{proposition}
\label{prop:class}
Let \(m>2R\). (a) \(\mathcal S\) consists exactly of the Hamiltonians of Eq.~\eqref{eq:parent} that commute with \(G_{\rm e}\) and \(G_{\rm o}\). (b) Let \(R\ge2\), and choose the independent couplings of \(\mathcal S\) once for all sizes. For almost every choice, the interactions connect the whole ring, and for every fixed width \(w\) and all sufficiently large \(n\), every conserved sum of densities supported on \(w\) consecutive cells lies in \(\spanof\{\id,H\}\).
\end{proposition}

The symmetries of \(\mathcal S\) reproduce the structure of Eq.~\eqref{eq:parent}. Commutation with \(T^h\) gives period \(h\). The spectral reflection \(\Xi\) exchanges the sublattices with a reflection and complex conjugation, and it sends the coefficient matrix at offset \(d\) and residue \(s\) to its transpose at residue \(\kappa_d(s)\), so \(\Xi H\Xi^{-1}=-H\) yields the signed relation between the sublattices and Eq.~\eqref{eq:rungs}. At a fixed point of \(\kappa_d\), the offset \(d\) is odd and the bond joins cells of opposite parity. Commutation with \(G_{\rm e}\) and \(G_{\rm o}\) then allows only its \(ZZ\) entry, which the antisymmetry required by Eq.~\eqref{eq:rungs} sets to zero. This proves part (a). Since every member of \(\mathcal S\) commutes with \(G_{\rm e}\) and annihilates every \(\ket{\Phi_c}\), it annihilates the projected products and hence every \(\ket{\psi_{\ell,g}}\). For part (b), the conserved sums of width \(w\) form the kernel of the linear map \(F\mapsto[H,F]\), which always contains \(\id\) and \(H\) and depends polynomially on the couplings. If one choice of couplings gives a kernel of dimension two, so does every choice outside the zero set of a nonzero polynomial, and the union of these exceptional sets over all sizes and widths has measure zero. The choice we use is the member
\begin{align}
 H&=K_a-K_b-\lambda\sum_j\big(X_{a_j}Y_{b_j}+Y_{a_j}X_{b_j}\big),
 \label{eq:example}\\
 K&=\sum_j\big(BZ_j+J'Z_jZ_{j+1}+J_xX_jX_{j+2}
 \nonumber\\
 &\qquad+J_yY_jY_{j+2}+J_zZ_jZ_{j+2}\big),
 \nonumber
\end{align}
which belongs to \(\mathcal S\) for every \(h\), \(c_0\) and all real couplings. Since \(K\) is invariant under reflection and transposition, the second term of Eq.~\eqref{eq:parent} reduces to \(-K_b\). For \(J'=\lambda=0\), splitting each sublattice by cell parity gives four anisotropic \(XYZ\) subchains in a field, with opposite signs on the two sublattices. By a theorem of Sanatani, Chiba, and Shiraishi, each subchain has only \(\id\) and its own Hamiltonian as local conserved quantities \cite{Sanatani2026}. The witness of part (b) takes \(B=1\), \(J_x\!:\!J_y\!:\!J_z=1\!:\!2\!:\!3\) with small \(J_x\), and small \(J'=\lambda\ne0\). The bonds \(J'\) and \(\lambda\) couple the subchains and connect the ring, and they remove every conserved combination of the subchain energies except \(H\) itself \cite{SM}. All members of Eq.~\eqref{eq:example} have two further symmetries that reverse the spectrum, which give them exponentially many zero modes. Other couplings in \(\mathcal S\) remove these symmetries \cite{SM}.

\end{document}

\title{Supplemental Material for ``Extensive Nonstabilizerness of Exact Infinite-Temperature Eigenstates''}
\author{Dongheng Qian}
\affiliation{State Key Laboratory of Surface Physics and Department of Physics, Fudan University, Shanghai 200433, China}
\affiliation{Shanghai Research Center for Quantum Sciences, Shanghai 201315, China}
\affiliation{Shanghai Artificial Intelligence Laboratory, Shanghai 200232, China}
\author{Zhaochen Liu}
\affiliation{Institut f\"ur Theoretische Physik und Astrophysik, Julius-Maximilians-Universit\"at W\"urzburg, Am Hubland, Campus S\"ud, 97074 W\"urzburg, Germany}
\affiliation{W\"urzburg--Dresden Cluster of Excellence ctd.qmat, 97074 W\"urzburg and 01062 Dresden, Germany}
\maketitle

\tableofcontents

Theorem, equation, and figure numbers without the prefix S refer to the main text.

%=====================================================================
\section{Energy variance and stabilizer nullity}
\label{S:nullity}

In this section, we prove the variance bound of Eq.~(3) and Theorems~1 and~2. Both theorems rest on sorting the terms of the Hamiltonian by their commutation with the stabilizer group of the eigenstate.

\subsection{The variance bound}
\label{S:variance}

Let \(H=\sum_{\mu=1}^{M_H}\lambda_\mu P_\mu\ne0\) be traceless, with distinct Pauli strings \(P_\mu\) of weight one or two and nonzero real coefficients \(\lambda_\mu\). We first note why zero modes are the natural candidates for infinite-temperature eigenstates. Since \(|\langle P_\mu\rangle|\le2\epsilon_4\) for every term, every eigenstate satisfies \(|E|\le2\epsilon_4\sum_\mu|\lambda_\mu|\). For local Hamiltonians, where \(\sum_\mu|\lambda_\mu|=O(N)\), an eigenstate with small \(\epsilon_4\) therefore has an energy density \(|E|/N\) of at most order \(\epsilon_4\), close to the zero energy of the maximally mixed state.

For a zero mode,
\begin{equation}
 0=\langle H^2\rangle=\sum_\mu \lambda_\mu^2+
 \sum_{\mu\ne\mu'}\lambda_\mu \lambda_{\mu'}\langle P_\mu P_{\mu'}\rangle .
 \label{S:eq:second-moment}
\end{equation}
For \(\mu\ne\mu'\), the product \(P_\mu P_{\mu'}\) is, up to a phase, a nonidentity Pauli string on a set \(A\) of at most four spins. Since it is traceless, \(\langle P_\mu P_{\mu'}\rangle=\operatorname{Tr}[(\rho_A-\id_A/2^{|A|})P_\mu P_{\mu'}]\), and H\"older's inequality gives \(|\langle P_\mu P_{\mu'}\rangle|\le2\epsilon_4\). Thus, for \(M_H\ge2\),
\begin{equation}
 \epsilon_4\ge
 \frac{\sum_\mu \lambda_\mu^2}
 {2[(\sum_\mu |\lambda_\mu|)^2-\sum_\mu \lambda_\mu^2]}
 \ge \frac{1}{2(M_H-1)} ,
 \label{S:eq:variance}
\end{equation}
where the second step uses \((\sum_\mu|\lambda_\mu|)^2\le M_H\sum_\mu\lambda_\mu^2\). Every zero mode has \(M_H\ge2\), since a single nonidentity Pauli term has no zero eigenvalue. For finite interaction range in a fixed lattice dimension, \(M_H=O(N)\). This proves Eq.~(3).

The same argument applies to an eigenstate at energy \(E\ne0\) after replacing \(H\) by \(H-E\), whose terms are the \(M_H\) Pauli strings and the identity with coefficient \(-E\). The product of two distinct terms is again, up to a phase, a nonidentity Pauli string on at most four spins. The second inequality in Eq.~\eqref{S:eq:variance} therefore holds with \(M_H+1\) terms in place of \(M_H\), and every eigenstate satisfies \(\epsilon_4\ge1/(2M_H)\).

For \(\epsilon_4=0\), these bounds reduce to the observation of Haselgrove, Nielsen, and Osborne that a state maximally mixed on every set of four spins is not an eigenstate of any two-body Hamiltonian other than a multiple of the identity \cite{Haselgrove2003}. Their bound on the distance between such a state and any eigenstate involves the same ratio \((\sum_\mu|\lambda_\mu|)^2/\sum_\mu\lambda_\mu^2\), whereas our bounds control the four-spin error of the eigenstate itself.

Four is the smallest subset size at which such a bound exists. Hokkyo constructed a stabilizer zero mode of a finite-range two-body Hamiltonian whose marginals on all sets of three spins are exactly maximally mixed \cite[Theorem~2]{Hokkyo2026}. Each term of his Hamiltonian anticommutes with four others, so that no term commutes with \(H\) and Theorem~2 applies. Hence no analogue of Eq.~\eqref{S:eq:variance} for \(\epsilon_3\) can hold, and neither can a nullity bound in terms of \(\epsilon_3\) like those of Theorems~1 and~2.

The variance bound also shows why zero modes at the variance scale need correlations between spins at distances of order \(N\). For fixed nonzero periodic couplings, \(\sum_\mu \lambda_\mu^2=\Theta(N)\). If \(\epsilon_4\le C/N\), each off-diagonal term in Eq.~\eqref{S:eq:second-moment} has modulus at most \(2C|\lambda_\mu \lambda_{\mu'}|/N\). In a chain, we assign to each Pauli string a representative site in its support. Only \(O(Nd)\) ordered pairs of strings have representative sites at most \(d\ge 1\) sites apart, and for bounded couplings their total contribution has modulus \(O(d)\). If \(d\) is a sufficiently small fixed fraction of \(N\), the remaining extensive cancellation must therefore come from terms separated by more than \(d\).

\subsection{Stabilizer group and syndrome classes}
\label{S:syndromes}

We encode a Pauli string, up to phase, by its label \(v=(x,z)\in\mathbb F_2^{2N}\), where \(x_j\) and \(z_j\) record an \(X\) or a \(Z\) factor on spin \(j\), and \(Y\) has both. Strings with labels \(u\) and \(v\) commute if \(\omega(u,v)=0\) and anticommute if \(\omega(u,v)=1\), where
\begin{equation}
 \omega(u,v)=\sum_j\bigl(u_{x,j}v_{z,j}+u_{z,j}v_{x,j}\bigr)\bmod2
\end{equation}
is a nondegenerate symplectic form.

The stabilizer group \(\mathcal G_\psi\) of a normalized state \(\ket\psi\) consists of the Pauli strings \(P\), including a phase, with \(P\ket\psi=\ket\psi\). We need four of its properties.
\begin{enumerate}
\item[(i)] The elements are signed Pauli strings \(\pm P\), as in the main text. An element with phase \(\pm i\) would have eigenvalues \(\pm i\) and could not leave \(\ket\psi\) unchanged.
\item[(ii)] Distinct elements have distinct labels, since \(P\) and \(-P\) cannot both leave \(\ket\psi\) unchanged.
\item[(iii)] The labels form a subspace \(\Lambda_\psi\subset\mathbb F_2^{2N}\) of dimension \(N-\nu\) with \(0\le\nu\le N\), and the corresponding elements commute, that is, \(\omega(u,v)=0\) for all \(u,v\in\Lambda_\psi\). Indeed, products of elements are elements, and multiplying Pauli strings adds their labels modulo two, so the labels form a subspace with \(|\mathcal G_\psi|=2^{\dim\Lambda_\psi}\) by (ii). Two anticommuting elements \(P\) and \(Q\) would give \(\ket\psi=QP\ket\psi=-PQ\ket\psi=-\ket\psi\). Since \(\omega\) is nondegenerate, a subspace on which it vanishes has dimension at most \(N\).
\item[(iv)] Every joint eigenspace of \(\mathcal G_\psi\) has dimension \(2^\nu\). For \(N-\nu\) independent generators \(S_i\), the projector onto it is \(\prod_i(\id\pm S_i)/2\). Every nontrivial product of the generators is traceless, and the trace of the projector is therefore \(2^N/2^{N-\nu}=2^\nu\).
\end{enumerate}

We now sort the terms of a Hamiltonian by their action on \(\ket\psi\). We write
\begin{equation}
 H=h_0\id+\sum_{\mu=1}^{M_H}\lambda_\mu P_\mu
\end{equation}
with \(M_H\ge1\), distinct Pauli strings \(P_\mu\) of weight one or two, and nonzero real coefficients \(\lambda_\mu\). Let \(p_\mu\) be the label of \(P_\mu\). The syndrome of \(P_\mu\) is the linear function \(s_\mu(v)=\omega(p_\mu,v)\) on \(\Lambda_\psi\), which records the stabilizers that anticommute with \(P_\mu\). For \(v\in\Lambda_\psi\) with stabilizer \(S_v\),
\begin{equation}
 S_vP_\mu\ket\psi=(-1)^{s_\mu(v)}P_\mu\ket\psi .
 \label{S:eq:syndrome}
\end{equation}
Terms with different syndromes give orthogonal vectors. If \(s_\mu\ne s_{\mu'}\), then \(P_\mu\ket\psi\) and \(P_{\mu'}\ket\psi\) are eigenvectors of the Hermitian operator \(S_v\) with different eigenvalues for some \(v\).

\begin{lemma}[Syndrome classes]
\label{S:lem:syndrome-classes}
Let \(H\ket\psi=E\ket\psi\), and include the identity as an additional term, with label \(0\) and trivial syndrome, whenever its coefficient \(h_0-E\) is nonzero. Terms with the same syndrome form a syndrome class. Let \(\lambda'_\mu\) be the coefficients of \(H-E\).
\begin{enumerate}
\item[(a)] Every syndrome class \(\mathcal C\) satisfies \(\sum_{\mu\in\mathcal C}\lambda'_\mu P_\mu\ket\psi=0\).
\item[(b)] Every class has \(t\ge1+1/(2\epsilon_4)\) members, and \(\epsilon_4>0\).
\item[(c)] The vectors \(P_\mu\ket\psi\) with \(\mu\in\mathcal C\) lie in one joint eigenspace of \(\mathcal G_\psi\), of dimension \(2^\nu\).
\end{enumerate}
\end{lemma}

\begin{proof}
(a) The vectors \(\phi_{\mathcal C}=\sum_{\mu\in\mathcal C}\lambda'_\mu P_\mu\ket\psi\) of different classes are mutually orthogonal and add up to \((H-E)\ket\psi=0\). Each of them therefore vanishes.

(b) A class cannot consist of the identity alone, since its coefficient would then vanish, and it cannot consist of a single Pauli term, since \(P_\mu\ket\psi\ne0\). Hence \(t\ge2\). Within a class, the off-diagonal Gram entries \(\langle P_\mu P_{\mu'}\rangle\) are expectation values of nonidentity Pauli strings on at most four spins, and their modulus is at most \(2\epsilon_4\). The estimate leading to Eq.~\eqref{S:eq:variance}, applied to \(\|\phi_{\mathcal C}\|^2=0\), then gives \(2\epsilon_4(t-1)\ge1\).

(c) By Eq.~\eqref{S:eq:syndrome}, all members of a class share the same eigenvalue of every \(S_v\).
\end{proof}

\subsection{Proof of Theorem~1}

Put \(x=2\epsilon_4\). If \(x\ge1\), the bound holds because \(2^{-\nu}\le1\), so we assume \(x<1\). We fix a syndrome class with \(t\) members and let \(\mathcal M\) be the Gram matrix of the unit vectors \(P_\mu\ket\psi\) in this class. By Lemma~\ref{S:lem:syndrome-classes}(c), \(\operatorname{rank}\mathcal M\le2^\nu\). Since \(\operatorname{Tr}\mathcal M=t\) and \(\operatorname{Tr}\mathcal M^2\le t+t(t-1)x^2\), the Cauchy--Schwarz inequality for the nonzero eigenvalues of \(\mathcal M\) gives
\begin{equation}
 \operatorname{rank}\mathcal M\ge\frac{(\operatorname{Tr}\mathcal M)^2}{\operatorname{Tr}\mathcal M^2}\ge\frac{t}{1+(t-1)x^2} .
\end{equation}
For \(x<1\), the right side \(f(t)=t/[1+(t-1)x^2]\) increases with \(t\), and \(t\ge1+1/x\) by Lemma~\ref{S:lem:syndrome-classes}(b). Hence \(f(t)\ge f(1+1/x)=1/x\), and \(2^\nu\ge1/(2\epsilon_4)\).

The overlaps and the rank alone cannot give a stronger bound, since a regular simplex of \(2^\nu+1\) unit vectors in \(\mathbb C^{2^\nu}\) sums to zero and has pairwise overlaps of modulus \(2^{-\nu}\).

\subsection{Proof of Theorem~2}

The proof compares two bounds on the rank of the matrix that records which terms of \(H\) anticommute. The rank is large, because every term anticommutes with at least one and at most \(\Delta_H\) other terms. On the other hand, it is at most \(2\nu\) plus twice the number of syndrome classes, and a small \(\epsilon_4\) allows only few classes. The nullity \(\nu\) must therefore be large.

Let \(\mathcal A\) be the \(M_H\times M_H\) binary matrix with \(\mathcal A_{\mu\mu'}=\omega(p_\mu,p_{\mu'})\), and let \(\Gamma\) be the number of syndrome classes. We show that the rank of \(\mathcal A\) over the binary field satisfies
\begin{equation}
 \frac{M_H}{\Delta_H}\le\operatorname{rank}\mathcal A\le2\nu+2\Gamma .
 \label{S:eq:rank-bounds}
\end{equation}

\textit{Number of classes.} Since \(H\) is traceless, the terms of Lemma~\ref{S:lem:syndrome-classes} are the \(M_H\) Pauli terms and, for an eigenstate at energy \(E\ne0\), the identity with coefficient \(-E\). The syndrome classes thus contain at most \(M_H+1\) terms in total, and by Lemma~\ref{S:lem:syndrome-classes}(b),
\begin{equation}
 \Gamma\le\frac{2(M_H+1)\epsilon_4}{1+2\epsilon_4} .
 \label{S:eq:syndrome-class-count}
\end{equation}

\textit{Upper bound.} Let \(\Lambda_H\) be the span of the labels \(p_\mu\). Since \(\mathcal A\) is the matrix of \(\omega\) on the spanning family \(\{p_\mu\}\), its rank equals the rank of \(\omega\) restricted to \(\Lambda_H\). We compare \(\Lambda_H\) with the labels of all Pauli strings that commute with \(\mathcal G_\psi\),
\begin{equation}
 \Lambda_\psi^\perp=\{u:\omega(u,v)=0\ \text{for all}\ v\in\Lambda_\psi\} .
\end{equation}
This subspace has dimension \(N+\nu\) and radical \(\Lambda_\psi^\perp\cap\Lambda_\psi=\Lambda_\psi\). The restriction of \(\omega\) to it therefore has rank \((N+\nu)-(N-\nu)=2\nu\). Since restricting a form to a subspace cannot increase its rank, \(\omega\) has rank at most \(2\nu\) on \(\Lambda_H\cap\Lambda_\psi^\perp\).

It remains to bound how much larger \(\Lambda_H\) is than this intersection. The map \(u\mapsto\omega(u,\cdot)\) from \(\Lambda_H\) to \(\Lambda_\psi^*\) has kernel \(\Lambda_H\cap\Lambda_\psi^\perp\). Its image is spanned by the syndromes of the Pauli terms, of which at most \(\Gamma\) are distinct. The intersection thus has codimension at most \(\Gamma\) in \(\Lambda_H\). Enlarging a subspace by \(d\) dimensions increases the rank of a form by at most \(2d\), which gives \(\operatorname{rank}\mathcal A\le2\nu+2\Gamma\).

\textit{Lower bound.} A term commutes with \(H\) if and only if it commutes with every term, because multiplying distinct Pauli strings by \(P_\mu\) gives distinct Pauli strings, whose commutators cannot cancel. Since no term commutes with \(H\), \(\mathcal A\) has no zero row. We choose \(\operatorname{rank}\mathcal A\) rows that span the row space. If a column vanished on all of them, it would vanish entirely, and by the symmetry of \(\mathcal A\) the corresponding row would vanish as well. Every one of the \(M_H\) columns therefore has a nonzero entry in at least one chosen row. Since each row has at most \(\Delta_H\) nonzero entries, \(M_H\le\Delta_H\operatorname{rank}\mathcal A\).

\textit{Conclusion.} Equation~\eqref{S:eq:rank-bounds} gives \(M_H\le2\Delta_H(\nu+\Gamma)\). Inserting Eq.~\eqref{S:eq:syndrome-class-count} and solving for \(\nu\) yields Eq.~(5).

For the second statement of Theorem~2, let \(\epsilon_4\le1/(8\Delta_H)\). Equation~\eqref{S:eq:syndrome-class-count} then gives \(\Gamma\le(M_H+1)/(4\Delta_H)\), and hence
\begin{equation}
 \nu\ge\frac{M_H}{2\Delta_H}-\Gamma\ge\frac{M_H-1}{4\Delta_H} .
 \label{S:eq:small-error}
\end{equation}
Since each term acts on at most two spins, \(M_H\ge N/2\) when \(H\) acts on every spin, which completes the proof.

\subsection{Remarks on Theorem~2}

We first discuss which Hamiltonians satisfy the condition of Theorem~2 that no term commutes with \(H\). Every \(H\) with more than one term that is nonintegrable in the sense of the main text satisfies it, since a term that commutes with \(H\) would be a local conserved quantity outside \(\spanof\{\id,H\}\). In particular, generic members of \(\mathcal S\) satisfy it. For \(R\ge2\), almost every choice of couplings in \(\mathcal S\), and sufficiently large sizes, a term that commutes with \(H\) would be a conserved sum of width \(R+1\) outside \(\spanof\{\id,H\}\), which Proposition~C2(b) excludes.

Several of the rigorous proofs cited in the main text establish a weaker property \cite{Shiraishi2019,Shiraishi2024,ShiraishiTasaki2026,Shiraishi2025}. They exclude local conserved quantities that extend over at least three or four consecutive lattice positions, up to about half the linear size, but leave shorter ones fully or partly open, and Ref.~\cite{Shiraishi2025} considers only translation-invariant ones. For finite-range Hamiltonians invariant under lattice translations, this weaker property still implies the condition of Theorem~2 on sufficiently large lattices.

To see this, suppose that a term \(P\) commutes with \(H\). Let \(P'\) be a translate of \(P\) along one lattice direction whose support is disjoint from that of \(P\). By translation invariance, \(P'\) also commutes with \(H\). The Pauli string \(PP'\) and the sum of its translates are then conserved, and this sum is translation invariant. Let \(d_P\) be the number of consecutive positions that \(P\) spans along the chosen direction. On sufficiently large lattices, every translation distance from \(d_P\) up to half the linear size gives disjoint supports. Along the chosen direction, \(PP'\) then spans \(d_P\) positions plus the translation distance, and along the other directions it spans as many positions as \(P\). We can therefore choose the distance such that this conserved quantity is one that the proofs exclude, which is a contradiction.

The condition does not, however, imply nonintegrability. In the transverse-field \(XY\) chain with nonzero field and bond couplings, each \(Z_j\) anticommutes with the bond terms at site \(j\), and each bond term anticommutes with a field term. No term therefore commutes with \(H\), although the chain maps to free fermions and has local conserved quantities beyond \(\id\) and \(H\). Theorem~2 thus also applies to some integrable models.

We finally note two extensions of the bound. First, for a zero mode at the variance scale, the assumption that \(H\) acts on every spin is not needed. If \(\epsilon_4\le C/N\), Eq.~\eqref{S:eq:variance} gives \(M_H-1\ge1/(2\epsilon_4)\ge N/(2C)\). By Eq.~\eqref{S:eq:small-error}, \(\nu\ge N/(8C\Delta_H)\) once \(N\ge8C\Delta_H\).

Second, the same argument controls Hamiltonians in which some terms commute with \(H\). Let \(L\) be the number of terms that do not. Deleting the zero rows and columns of \(\mathcal A\) does not change its rank, and the remaining \(L\times L\) matrix has no zero row. Hence
\begin{equation}
 L\le\Delta_H\operatorname{rank}\mathcal A\le2\Delta_H(\nu+\Gamma).
\end{equation}
For a finite-range Hamiltonian, \(\nu=O(\log N)\) and \(\epsilon_4=O(1/N)\) give \(\Gamma=O(1)\) and \(L=O(\log N)\). All but \(O(\log N)\) terms then commute with \(H\), as stated in the main text.

%=====================================================================
\section{The explicit zero modes}
\label{S:states}

In this section, we establish the properties of the states \(\ket{\psi_{\ell,g}}\) of Eq.~(7). We first determine their quantum numbers. We then derive a trace formula for overlaps of Bell-pair products, which gives the normalization of the states and bounds the interference between different branches. This bound yields the stabilizer nullity of Theorem~3(a) and, together with Theorem~B1, the marginal bounds of Theorem~3(b). We further extend the marginal bounds to growing subsets and prove a volume law for the half-chain entanglement. We finally show that the states can be evaluated efficiently on a classical computer.

\subsection{Quantum numbers}
\label{S:labels}

\textit{Parities.} On the ring of the main text, cell \(j\) contains the sites \(a_j=2j\) and \(b_j=2j+1\), and cell labels are taken modulo \(m\). The parities are
\begin{equation}
 G_{\rm e}=\prod_{j\ {\rm even}}Z_{a_j}Z_{b_j},\qquad
 G_{\rm o}=\prod_{j\ {\rm odd}}Z_{a_j}Z_{b_j} .
\end{equation}
Their product \(G_{\rm e}G_{\rm o}=Z^{\otimes N}\) acts trivially on every \(\ket{\Phi_c}\), since \(ZZ\ket{\Phi^+}=\ket{\Phi^+}\). Since \(c\) is odd, the two cells \(j\) and \(c-j\) joined by a pair have opposite parity, so that \(G_{\rm e}\ket{\Phi_c}\) carries \(\ket{\Phi^-}\) on every pair and is orthogonal to \(\ket{\Phi_c}\). The projected product \(\ket{\Phi_{c,g}}\) is therefore normalized and has \(G_{\rm e}=G_{\rm o}=g\).

\textit{Translation.} The translation \(T\) acts as \(TO_{a_j}T^{-1}=O_{a_{j+1}}\) for every one-spin operator \(O\), and likewise on sublattice \(b\). A translation by \(t\) cells maps the pair \(a_j,b_{c-j}\) to \(a_{j+t},b_{c-j+t}\) and hence moves the center by \(2t\). A translation by \(h\) cells thus maps \(c_r\) to \(c_{r+2}\), and this shift runs through all centers because \(n\) is odd. It commutes with \(G_{\rm e}\) because \(h\) is even. Hence \(\ket{\psi_{\ell,g}}\) is an eigenstate of \(T^h\) with eigenvalue \(\ee^{4\pi i\ell/n}\). Since \(n\) is odd, these eigenvalues differ for different \(\ell\), and the \(2n\) states \(\ket{\psi_{\ell,g}}\) are mutually orthogonal.

\subsection{Interference between branches}
\label{S:interference}

Both parts of Theorem~3 rest on a bound on the interference between branches, which we derive in the setting of Theorem~B1. The same trace formula gives the exact overlaps of the products \(\ket{\Phi_c}\) and hence the normalization in Eq.~(7).

\textit{Setting.} We split the \(N=2m\) spins into a left set \(\mathcal L=\{a_0,\ldots,a_{m-1}\}\) and a right set \(\mathcal R=\{b_0,\ldots,b_{m-1}\}\), and take \(n\) matchings \(\pi_r\) that share no pair. Since each left spin has \(m\) possible partners, \(n\le m\). The branches are
\begin{equation}
 \ket{B_r}=\bigotimes_{j=0}^{m-1}
 \bigl[(\id\otimes U_{r,j})\ket{\Phi^+}\bigr]_{a_j,b_{\pi_r(j)}} ,
 \label{S:eq:matching-branch}
\end{equation}
and \(\ket{\psi}\propto\sum_r\alpha_r\ket{B_r}\) with \(\sum_r|\alpha_r|^2=1\), weights \(w_r=|\alpha_r|^2\), and largest weight \(w_*=\max_rw_r\ge1/n\).

\textit{Matrix elements as traces.} Let \(V_r\) be the unitary map from the Hilbert space of the left spins to that of the right spins that moves the state of \(a_j\) to \(b_{\pi_r(j)}\) and then applies \(U_{r,j}\). In the computational basis, \(\ket{B_r}=2^{-m/2}\sum_x\ket{x}_{\mathcal L}\otimes V_r\ket{x}_{\mathcal L}\), where \(x\) runs over \(m\)-bit strings. For a Pauli string \(P=P_{\mathcal L}\otimes P_{\mathcal R}\),
\begin{equation}
 \mel{B_r}{P}{B_s}
 =2^{-m}\operatorname{Tr}
 \bigl(P_{\mathcal L}^{\mathsf T}V_r^\dagger P_{\mathcal R}V_s\bigr).
 \label{S:eq:trace}
\end{equation}

\textit{Counting cycles.} The operator inside the trace permutes the left spins by \(\pi_r^{-1}\circ\pi_s\) and applies single-spin unitaries. Its trace is therefore a product over the cycles of this permutation. Each cycle contributes the trace of a product of \(2\times2\) unitaries, of modulus at most two. For \(r\ne s\), the permutation has no fixed point, because a fixed point would be a pair shared by both matchings. It therefore has at most \(m/2\) cycles, and
\begin{equation}
 |\mel{B_r}{P}{B_s}|\le 2^{-m/2}\qquad(r\ne s).
 \label{S:eq:interference}
\end{equation}
This is the bound used in the proof sketch of Theorem~3, and it holds for Pauli strings of every weight, including \(P=\id\).

\textit{Projected products.} The products \(\ket{\Phi_{c_r}}\) of Eq.~(6) are branches of this form, with \(\pi_r(j)=c_r-j\) and \(U_{r,j}=\id\), and the products \(G_{\rm e}\ket{\Phi_{c_r}}\) are branches with the same matchings. Each projected product is a sum of two such branches with coefficients \(1/\sqrt2\). Its Pauli matrix elements with projected products of other centers are therefore bounded by
\begin{equation}
 |\mel{\Phi_{c,g}}{P}{\Phi_{c',g}}|\le\delta_m=2^{1-m/2}\qquad(c\ne c').
 \label{S:eq:projected-interference}
\end{equation}

\textit{Normalization.} For \(P=\id\) and \(U_{r,j}=\id\), each cycle contributes a factor of two. For two products whose centers differ by \(t\) in the index \(r\), the relative permutation of the pairings is a translation by \(ht\) cells, which has \(h\gcd(n,t)\) cycles, and the overlap is
\begin{equation}
 \langle\Phi_{c_r}|\Phi_{c_{r+t}}\rangle=2^{h\gcd(n,t)-m} .
\end{equation}
Each cycle has the odd length \(n/\gcd(n,t)\). An insertion of \(G_{\rm e}\) places one factor \(Z\) on every site of a cycle, because each step of the cycle passes through the two spins of a Bell pair, exactly one of which lies in an even cell. The product of an odd number of these factors is \(Z\), whose trace vanishes. The projected products at fixed \(g\) thus have the same Gram matrix as the unprojected ones, and the squared norm in Eq.~(7) is
\begin{equation}
 \mathcal N_{\ell,g}
 =n\sum_{t=0}^{n-1}\ee^{-2\pi i\ell t/n}
 2^{h\gcd(n,t)-m},\qquad \gcd(n,0)=n .
 \label{S:eq:norm}
\end{equation}
It is positive for every \(n\), since the term with \(t=0\) equals one, each term with \(t\ne0\) is at most \(2^{-m/2}\), and \((n-1)2^{-m/2}<1\).

\subsection{Stabilizer nullity}
\label{S:nullity-states}

We now prove Theorem~3(a), that is, \(|\mathcal G_\psi|=2^{2h}\) for \(\ket\psi=\ket{\psi_{\ell,g}}\). For the upper bound \(|\mathcal G_\psi|\le2^{2h}\), or \(\nu\ge N-2h\), we show that every element of \(\mathcal G_\psi\) stabilizes every projected product and count the labels with this property. This step uses the interference bound and requires sufficiently large \(n\). For the lower bound \(|\mathcal G_\psi|\ge2^{2h}\), or \(\nu\le N-2h\), we exhibit \(2^{2h}\) elements, which holds for every \(n\).

\textit{Notation.} Let \(\Lambda_c\) be the label space of the stabilizer group of \(\ket{\Phi_c}\). It consists of the labels that carry the same Pauli operator on \(a_j\) and \(b_{c-j}\) for every \(j\), and it has dimension \(N\). Let \(e\) be the label of \(G_{\rm e}\). Then \(e\notin \Lambda_c\), because \(G_{\rm e}\) acts with \(Z\) on exactly one spin of each pair.

\textit{A single projected product.} We evaluate a Pauli string \(P\) in \(\ket{\Phi_{c,g}}\). With expectation values in \(\ket{\Phi_c}\),
\begin{equation}
 x_c=\mel{\Phi_{c,g}}{P}{\Phi_{c,g}}=\tfrac12\bigl[\langle P\rangle_c+g\langle PG_{\rm e}\rangle_c+g\langle G_{\rm e}P\rangle_c+\langle G_{\rm e}PG_{\rm e}\rangle_c\bigr].
\end{equation}
In the stabilizer state \(\ket{\Phi_c}\), a Pauli string has expectation value \(\pm1\) if its label lies in \(\Lambda_c\), and zero otherwise. If the label of \(P\) lies in \(\Lambda_c\), the middle terms vanish and \(x_c\in\{0,\pm1\}\). If it lies in \(\Lambda_c+e\), the outer terms vanish. In that case \(x_c=\pm1\) when \(P\) commutes with \(G_{\rm e}\), while the middle terms cancel when \(P\) anticommutes with \(G_{\rm e}\), since \(PG_{\rm e}\) is then anti-Hermitian. In all other cases \(x_c=0\). Hence \(x_c\in\{-1,0,1\}\), and \(x_c\ne0\) only if the label of \(P\) lies in \(\Lambda_c+\langle e\rangle\).

\textit{Superposition of all centers.} By Eqs.~\eqref{S:eq:projected-interference} and~\eqref{S:eq:norm},
\begin{equation}
 \mel{\psi_{\ell,g}}{P}{\psi_{\ell,g}}=\frac{\sum_rx_{c_r}+y}{\mathcal N_{\ell,g}},\qquad
 |y|\le n(n-1)\delta_m,\qquad |\mathcal N_{\ell,g}-n|\le n(n-1)\delta_m .
\end{equation}
Suppose that the signed Pauli string \(P\) leaves the state unchanged. Then \(\sum_rx_{c_r}\ge n-2n(n-1)\delta_m\). Once \(2n(n-1)\delta_m<1\), this forces \(x_c=1\) for every center, and \(P\) stabilizes every projected product. The label of \(P\) then lies in \((\Lambda_{c_0}+\langle e\rangle)\cap(\Lambda_{c_0+h}+\langle e\rangle)\). It remains to count these labels.

\textit{Shared stabilizers.} Let \(\Lambda_\cap=\Lambda_{c_0}\cap\Lambda_{c_0+h}\). A label in \(\Lambda_\cap\) carries the same Pauli operator on \(b_{c_0-j}\) and \(b_{c_0+h-j}\). Its pattern on sublattice \(b\) therefore has period \(h\), and the pattern on sublattice \(a\) follows from it. Hence \(\dim\Lambda_\cap=2h\), and \(\Lambda_\cap\subset\Lambda_c\) for every center.

\textit{Upper bound.} We next show that
\begin{equation}
 (\Lambda_{c_0}+\langle e\rangle)\cap(\Lambda_{c_0+h}+\langle e\rangle)=\Lambda_\cap\oplus\langle e\rangle .
\end{equation}
This holds if \(e\notin\Lambda_{c_0}+\Lambda_{c_0+h}\). By property (iii) of Sec.~\ref{S:syndromes} with \(\nu=0\), \(\omega\) vanishes on each \(\Lambda_c\). Since \(\Lambda_c^\perp\) also has dimension \(N\), it equals \(\Lambda_c\). Hence \((\Lambda_{c_0}+\Lambda_{c_0+h})^\perp=\Lambda_{c_0}^\perp\cap\Lambda_{c_0+h}^\perp=\Lambda_\cap\), and \(\Lambda_{c_0}+\Lambda_{c_0+h}=\Lambda_\cap^\perp\). Consider the label \(v_X\) with \(X\) on \(b_k\) for \(h\mid k\), and on \(a_j\) for \(j\equiv c_0\pmod h\). It lies in \(\Lambda_\cap\) and meets the even cells on the \(n\) sites \(b_k\). Since \(n\) is odd, it anticommutes with \(G_{\rm e}\), and hence \(e\notin\Lambda_\cap^\perp\). Moreover, since \(gG_{\rm e}\) belongs to \(\mathcal G_\psi\), every label of \(\mathcal G_\psi\) commutes with \(e\). Let \(\Lambda_\cap^0\) be the labels in \(\Lambda_\cap\) that commute with \(e\). Because \(v_X\) does not, \(\dim\Lambda_\cap^0=2h-1\). The labels of \(\mathcal G_\psi\) thus lie in \(\Lambda_\cap^0\oplus\langle e\rangle\), which has dimension \(2h\), and \(|\mathcal G_\psi|\le2^{2h}\).

\textit{Lower bound.} Conversely, every label in \(\Lambda_\cap^0\oplus\langle e\rangle\) is the label of an element of \(\mathcal G_\psi\). The string of a label in \(\Lambda_\cap^0\) acts on each pair of every \(\ket{\Phi_c}\) as \(\id\id\), \(XX\), \(YY\), or \(ZZ\). It multiplies every \(\ket{\Phi_c}\) by the same sign \((-1)^{n_Y}\), where \(n_Y\) is its number of \(Y\) operators on sublattice \(b\). Since it also commutes with \(G_{\rm e}\), it belongs to \(\mathcal G_\psi\) up to this sign, and so does its product with \(gG_{\rm e}\). Together with the upper bound, this gives
\begin{equation}
 |\mathcal G_\psi|=2^{2h},\qquad \nu=N-2h .
\end{equation}

\textit{Range of validity.} The lower bound \(|\mathcal G_\psi|\ge2^{2h}\) does not use the interference bound and holds for every \(n\). The upper bound requires \(2n(n-1)\delta_m<1\), which for \(h=2\) holds for \(n\ge9\). At \(N=12\) and \(20\), where \(n=3\) and \(5\), a numerical computation of the stabilizer group gives the same value \(\nu=N-4\).

\subsection{Marginals}
\label{S:marginals}

We next prove Theorem~B1 and then adapt it to the projected products, which gives Theorem~3(b). The idea is to compare the superposition with the incoherent mixture of its branches, whose marginals follow from counting the Bell pairs inside a subset. Since partial traces cannot increase the trace distance, the maximum in Eq.~(1) is attained on a subset of exactly \(k\) spins for \(k\le N\).

\textit{Upper bound for the mixture.} The incoherent mixture of branches has the marginal \(\rho_A^{\rm mix}=\sum_rw_r\operatorname{Tr}_{\bar A}\ket{B_r}\!\bra{B_r}\) on a subset \(A\). We call a Bell pair of a branch complete if both of its spins lie in \(A\). The marginal of a single branch is maximally mixed if \(A\) contains no complete pair of that branch. If \(A\) contains \(k_{\mathcal L}\) left spins and \(k_{\mathcal R}\) right spins, it contains \(k_{\mathcal L}k_{\mathcal R}\) possible pairs, and each of them occurs in at most one branch. The branches with a complete pair inside \(A\) thus have total weight at most \(k_{\mathcal L}k_{\mathcal R}w_*\), and
\begin{equation}
 D(\rho_A^{\rm mix},\id_A/2^{|A|})\le k_{\mathcal L}k_{\mathcal R}w_*\le \frac{k^2}{4}\,w_*\qquad(|A|\le k).
\end{equation}

\textit{Lower bound for the mixture.} We choose the two spins of a Bell pair of a branch with weight \(w_*\). The mixture marginal on these spins is that branch's pure Bell state with weight \(w_*\) plus \(\id/4\) with weight \(1-w_*\). Its trace distance from \(\id/4\) is \(3w_*/4\).

\textit{Coherence between branches.} The superposition differs little from this mixture. By Eq.~\eqref{S:eq:interference} and \(\sum_{r\ne s}|\alpha_r\alpha_s|\le n-1\), the squared norm of \(\sum_r\alpha_r\ket{B_r}\) differs from one by at most \(\eta=(n-1)2^{-m/2}\), and each of its Pauli expectation values differs from the mixture value by at most \(\eta\). After normalization, each Pauli expectation value in \(\ket\psi\) differs from its mixture value by at most \(2\eta/(1-\eta)\). Expanding \(\rho_A-\rho_A^{\rm mix}\) in the Pauli strings on \(A\) and bounding its trace norm by its Hilbert--Schmidt norm gives
\begin{equation}
 D(\rho_A,\rho_A^{\rm mix})\le
 \frac{2^{|A|}\eta}{1-\eta}.
 \label{S:eq:mixture-error}
\end{equation}
Applying the mixture bounds to a subset of at most \(k\) spins and to the chosen pair, and adding Eq.~\eqref{S:eq:mixture-error}, gives Eq.~(B1). This proves Theorem~B1.

\textit{Projected products.} The projection changes this argument in two places. First, the interference between different centers is now bounded by \(\delta_m\) of Eq.~\eqref{S:eq:projected-interference}. Second, the projection creates cross terms between \(\ket{\Phi_c}\) and \(G_{\rm e}\ket{\Phi_c}\). A subset of fewer than \(m\) spins misses at least one pair completely. On that pair \(\ket{\Phi^+}\) and \(\ket{\Phi^-}\) are orthogonal, and tracing it out removes the cross terms. On the two spins of a complete pair, the projected product has the marginal \((\id+ZZ)/4\), the average of the two Bell states.

With this pair marginal in place of a pure Bell state, the argument above applies. For a superposition of projected products at fixed \(g\) with largest weight \(w_*\), and for every \(k\) with \(2\le k<m\),
\begin{equation}
 \frac{w_*}{2}-O(n\delta_m)
 \le \epsilon_k\le\frac{k^2}{4}\,w_*+O(2^kn\delta_m).
\end{equation}
The lower bound uses the trace distance \(1/2\) between \((\id+ZZ)/4\) and \(\id/4\) on a single pair. For the states of Eq.~(7), \(w_*=1/n\).

\textit{One spin.} The \(X\) and \(Y\) expectation values vanish because a single \(X\) or \(Y\) anticommutes with \(G_{\rm e}\) or \(G_{\rm o}\). The \(Z\) expectation value vanishes because the global spin flip \(X^{\otimes N}\) leaves the state unchanged. Indeed, the flip fixes every \(\ket{\Phi^+}\) and commutes with \(G_{\rm e}\), which has an even number \(m\) of factors \(Z\). Thus \(\epsilon_1=0\) exactly.

\textit{Two and three spins.} Two spins form a pair in at most one branch, which gives \(\epsilon_2=1/(2n)\) for the mixture. Three spins can contain two possible pairs, which then share a spin and belong to different branches. The two \(ZZ\) operators commute, and their signs are independent in the maximally mixed state. For mixture weights \(w_r\) and \(w_s\) on the two pairs, the trace distance is therefore \(\max(w_r,w_s)/2\), and hence \(\epsilon_3=\epsilon_2=1/(2n)\) for the mixture. Equation~\eqref{S:eq:mixture-error}, with \(\eta\) replaced by \((n-1)\delta_m\), bounds the corrections from coherence. This proves Theorem~3(b).

\subsection{Growing subsets}
\label{S:growing}

We now show that the thermal character of these states extends to subsets whose size grows with \(N\), as stated in the main text, and determine the scale at which the pairing structure becomes visible. We work in the general setting of Sec.~\ref{S:interference} and, for a subset of \(k\) spins, denote by \(p_r\) the number of complete pairs of branch \(r\).

\begin{theorem}[Growing subsets]
\label{S:thm:growing}
(a) Take equal weights \(w_r=1/n\) and \(\eta<1\). For every integer \(u\ge1\) and \(k\le N\),
\begin{equation}
 \epsilon_k\le \frac{k^2}{4nu}
 +\frac{k\sqrt{u}\,2^u}{4n}
 +\frac{2^k\eta}{1-\eta} .
 \label{S:eq:growing-upper}
\end{equation}
With \(u=\lfloor(\log_2 n)/4\rfloor\), the right side tends to zero as \(n\to\infty\) for every \(k=o(\sqrt{n\log n})\).

(b) For \(n\ge2\) and \(m>32\ln n\), there is a subset \(A\) of \(O(\sqrt{m\log n})\) spins with at least \(p_0=\lfloor16\ln n\rfloor\) complete pairs of every matching. For all weights and phases, every such subset satisfies
\begin{equation}
 D(\rho_A,\id_A/2^{|A|})\ge 1-n4^{-p_0}.
 \label{S:eq:growing-lower}
\end{equation}
\end{theorem}

\begin{proof}
\textit{Part (a): strategy.} We fix a subset \(A\) of \(k\) spins and start from the mixture of branches. Branches with at least \(u\) complete pairs are rare, and we bound them by their total weight. Branches with fewer than \(u\) complete pairs are numerous but have few nonzero Pauli expectation values, and we bound them by the Hilbert--Schmidt norm.

\textit{Branches with many complete pairs.} Each possible pair occurs in only one branch, and therefore \(\sum_r p_r\le k^2/4\). At most \(k^2/(4u)\) branches thus have \(p_r\ge u\). Their share of the mixture contributes at most \(k^2/(4nu)\) to its trace distance from the maximally mixed state.

\textit{Branches with few complete pairs.} In a branch with \(p_r<u\), the marginal on \(A\) is a product of \(p_r\) pure Bell states and maximally mixed single spins. A Pauli string has a nonzero expectation value only if its support is a union of complete pairs, and the squares of the nonidentity Pauli expectation values sum to \(4^{p_r}-1\).

Only few branches contribute to the same Pauli string. A nonidentity Pauli string that contributes to any of these branches has fewer than \(u\) sites on each side of its support. One of its left spins therefore has fewer than \(u\) possible partners in the support. Since each partner specifies a unique branch, each Pauli coefficient receives fewer than \(u\) contributions. Moreover, at most \(k^2/4\) branches have any complete pair. The Cauchy--Schwarz inequality then gives
\begin{equation}
 \sum_{P\ne\id}\left|
     \frac1n\sum_{r:p_r<u}\mel{B_r}{P}{B_r}\right|^2
 \le \frac{u4^u k^2}{4n^2},
\end{equation}
where the Pauli strings have support in \(A\). By the Hilbert--Schmidt inequality, half the square root of this sum bounds the contribution of these branches to the trace distance. This is the second term of Eq.~\eqref{S:eq:growing-upper}. Adding the coherence correction of Eq.~\eqref{S:eq:mixture-error} proves Eq.~\eqref{S:eq:growing-upper}.

\textit{The limit \(n\to\infty\).} For \(n\ge256\), the choice of \(u\) satisfies \((\log_2n)/8\le u\le(\log_2n)/4\). The first two terms of Eq.~\eqref{S:eq:growing-upper} are then at most \(2k^2/(n\log_2n)\) and \(k\sqrt{\log_2n}/(8n^{3/4})\), and both vanish for \(k=o(\sqrt{n\log n})\). Since \(n\le m\), we have \(\eta\le(m-1)2^{-m/2}\le3/4\), and the last term is at most \(4\cdot2^km\,2^{-m/2}\). It vanishes because \(k=o(\sqrt{n\log n})\) and \(n\le m\) give \(k=o(m)\).

\textit{Part (b): existence of the subset.} We choose the subset at random and include each site independently with probability \(\theta=\sqrt{32\ln n/m}\), which is less than one because \(m>32\ln n\). The pairs of one matching are disjoint, and its number of complete pairs is therefore binomial with mean \(\bar p=m\theta^2=32\ln n\). A Chernoff bound gives probability at most \(\ee^{-\bar p/8}=n^{-4}\) that this number falls below \(\bar p/2\). With probability at least \(1-n^{-3}\), every matching thus has at least \(\bar p/2\) complete pairs. The expected size of the subset is \(2m\theta\), and its size is therefore at most \(4m\theta\) with probability at least one half. Both events hold together with positive probability, and such a subset exists.

\textit{Part (b): lower bound.} On such a subset, each branch marginal is supported on a subspace of dimension at most \(2^{|A|}4^{-p_0}\), because every complete pair is in a pure state. The marginal of the superposition is supported on the span of these subspaces, of dimension at most \(n2^{|A|}4^{-p_0}\). A state supported on a subspace of dimension \(d'\) has trace distance at least \(1-d'/2^{|A|}\) from \(\id_A/2^{|A|}\), and Eq.~\eqref{S:eq:growing-lower} follows.
\end{proof}

\textit{Scale of the subsets.} For \(n\) proportional to \(N\), part (a) gives \(\epsilon_k\to0\) for every \(k=o(\sqrt{N\log N})\), for example \(k=\lfloor\sqrt N\rfloor\). Part (b) gives subsets of \(O(\sqrt{N\log N})\) spins that distinguish the state from infinite temperature almost perfectly.

\textit{States of Eq.~(7).} Both statements carry over to the projected products. In part (b), the bound becomes \(1-2n4^{-p_0}\), since each projected product is a sum of two Bell-pair products with the same matching. In part (a), for \(k<m\), each projected marginal on \(k\) spins is an average of the marginals of two Bell-pair products, and its Pauli coefficients are again supported on unions of complete pairs. Convexity of the squared Hilbert--Schmidt norm then gives the coefficient bound behind Eq.~\eqref{S:eq:growing-upper}. Hence \(\epsilon_k\to0\) for \(k=o(\sqrt{N\log N})\) at fixed \(h\).

\subsection{Half-chain entanglement}
\label{S:entanglement}

We now prove the volume law stated in the main text. A single mirror-pair product has zero entanglement across a cut that none of its pairs crosses \cite[Sec.~IV\,D]{AntipinSengupta2026}, and in general its entanglement equals its number of crossing pairs. For a superposition, we must control the Schmidt probabilities. The idea is that only about a quarter of the branches have few crossing pairs, and that the other branches spread their weight over exponentially many Schmidt probabilities.

\textit{Crossing pairs.} We cut the ring into the set \(\mathcal I\) of the first \(m/2\) cells and the rest. In \(\ket{\Phi_c}\), the spins \(a_j\) with \(j\in\mathcal I\) have partners \(b_{c-j}\) with \(c-j\) in \(c-\mathcal I=\mathcal I+\tilde c\), where \(\tilde c=c-m/2+1\bmod m\). A pair crosses the cut if exactly one of \(j\) and \(c-j\) lies in \(\mathcal I\). The number of crossing pairs is therefore
\begin{equation}
 m-2|\mathcal I\cap(\mathcal I+\tilde c)|=2\min(\tilde c,m-\tilde c),
\end{equation}
and each crossing pair contributes one bit of entanglement. Since the centers are spaced by \(h\), at most a fraction \(1/4+O(1/n)\) of them have fewer than \(m/4\) crossing pairs. We call the corresponding branches low-crossing and the others high-crossing.

\textit{Two parts of the state.} We write a normalized state of Eq.~(7) as the sum of its low-crossing part and its high-crossing part. Since different branches are almost orthogonal, the low-crossing part has squared norm at most \(1/4+o(1)\). For a product with at least \(m/4\) crossing pairs, the coefficient matrix across the cut has operator norm at most \(2^{-m/8}\), and the projection increases this bound by at most a factor \(\sqrt2\). The high-crossing part is a sum of at most \(n\) such terms with coefficients of order \(1/\sqrt n\), and its operator norm is therefore \(O(\sqrt n\,2^{-m/8})\).

\textit{Largest Schmidt probabilities.} Let \(\chi=\lfloor2^{m/8}\rfloor\), and project the state onto the left Schmidt vectors that carry its \(\chi\) largest Schmidt probabilities. The projected high-crossing part has norm at most \(\sqrt\chi\) times its operator norm, which is \(O(\sqrt{\chi n}\,2^{-m/8})=o(1)\). Adding the low-crossing part shows that the \(\chi\) largest probabilities sum to at most \(1/4+o(1)\).

\textit{Entropy.} The remaining probabilities sum to at least \(3/4-o(1)\), and each of them is at most \(1/\chi\). The half-chain von Neumann entropy in bits therefore satisfies
\begin{equation}
 \bigl(\tfrac34-o(1)\bigr)\log_2 \chi
 =\bigl(\tfrac{3}{64}-o(1)\bigr)N
 \le S_{\rm half}\le \frac N2
\end{equation}
for all labels \(\ell\) and \(g\).

\subsection{Classical evaluation}
\label{S:classical}

Despite their volume-law entanglement, the states can be evaluated efficiently on a classical computer, as stated in the main text. A product \(\ket{\Phi_c}\) has amplitude \(2^{-m/2}\) on a computational basis string if the bits agree on each of its pairs, and zero otherwise. The projection multiplies this amplitude by \((1+gz_{\rm e})/\sqrt2\), where \(z_{\rm e}=\pm1\) is the \(G_{\rm e}\) eigenvalue of the string. Summing over the \(n\) centers, one amplitude of \(\ket{\psi_{\ell,g}}\) takes \(O(nm)\) operations. Overlaps and Pauli expectation values are sums of the matrix elements \(\mel{\Phi_{c,g}}{P}{\Phi_{c',g}}\) over pairs of centers. Each of them combines four traces of the form of Eq.~\eqref{S:eq:trace}, and each trace is a product over cycles that takes \(O(m)\) operations. A Pauli expectation value of \(\ket{\psi_{\ell,g}}\) therefore takes \(O(n^2m)\) operations.

%=====================================================================
\section{Local parents and the symmetry class}
\label{S:parents}

In this section, we prove Theorem~C1 and Proposition~C2, which together give Theorem~4. Section~\ref{S:parent} derives the equations that the coefficients of \(H\) must satisfy for its terms to cancel on a Bell-pair product, and solves them at all centers. Section~\ref{S:class} shows that the symmetries of \(\mathcal S\) impose the same relations. Section~\ref{S:tinv} introduces the translation-invariant members of \(\mathcal S\), which include Eq.~(C3). Section~\ref{S:witness} proves that generic members of \(\mathcal S\) are nonintegrable.

Throughout, \(i\), \(j\), and \(k\) denote cell labels modulo \(m\), and the range of a bond is the distance between its cells around the ring. We take \(m>2R\), which gives each bond a unique offset in \(\{-R,\ldots,R\}\).

\subsection{The cancellation equations and Theorem~C1}
\label{S:parent}

\textit{General Hamiltonian.} Let \(\sigma=(X,Y,Z)\) and \(\sigma^{\mathsf T}=(X,-Y,Z)\). We write a traceless Hamiltonian with one- and two-spin terms of range at most \(R\) as
\begin{equation}
\begin{split}
 H={}&\sum_i\bigl(u^a_i\cdot\sigma_{a_i}+u^b_i\cdot\sigma^{\mathsf T}_{b_i}\bigr)
 +\sum_{i<j}\bigl(\sigma_{a_i}\cdot K^a_{ij}\,\sigma_{a_j}
 +\sigma^{\mathsf T}_{b_i}\cdot K^b_{ij}\,\sigma^{\mathsf T}_{b_j}\bigr)\\
 &+\sum_{i,k}\sigma_{a_i}\cdot C_{ik}\,\sigma^{\mathsf T}_{b_k} .
\end{split}
 \label{S:eq:general-H}
\end{equation}
The vectors \(u_i\) and the \(3\times3\) matrices \(K_{ij}=K_{ji}^{\mathsf T}\) and \(C_{ik}\) are real and may depend on position, and the matrices vanish beyond range \(R\). In the notation of Eq.~(C1), \(C_{d,s}\) is the matrix \(C_{ik}\) with \(i\equiv s\pmod h\) and \(k=i+d\).

\textit{Moving operators through Bell pairs.} By the identity
\begin{equation}
 (\id\otimes O)\ket{\Phi^+}=(O^{\mathsf T}\otimes\id)\ket{\Phi^+},
\end{equation}
\(\sigma^{\mathsf T}\) on \(b_k\) acts on \(\ket{\Phi_c}\) as \(\sigma\) on its Bell partner \(a_{c-k}\). Four terms of \(H\) therefore act on a given pair of sites \(a_i,a_j\). These are the bond \(a_i,a_j\), the bond \(b_{c-i},b_{c-j}\), and the two \(a\)--\(b\) bonds \(a_i,b_{c-j}\) and \(a_j,b_{c-i}\) [Fig.~2(b)]. Since \(\ket{\Phi_c}\) is maximally entangled between the sublattices, \(H\ket{\Phi_c}=0\) holds if and only if all coefficients of the moved operator vanish. This gives the cancellation equations
\begin{align}
 K^a_{ij}+K^b_{c-i,c-j}+C_{i,c-j}+C_{j,c-i}^{\mathsf T}&=0\qquad(i\ne j),
 \label{S:eq:pair}\\
 u^a_i+u^b_{c-i}&=0,
 \label{S:eq:field}\\
 C_{i,c-i}-C_{i,c-i}^{\mathsf T}&=0,
 \label{S:eq:partner}
\end{align}
together with \(\sum_i\operatorname{Tr}C_{i,c-i}=0\). All conditions except the first come from terms that act on a single site. The bond \(a_i,b_{c-i}\) joins Bell partners, and both of its operators act on \(a_i\). The trace of \(C_{i,c-i}\) then gives a multiple of the identity, and the antisymmetric part gives Pauli matrices with imaginary coefficients, which cannot cancel the real fields.

\textit{Equations~(C1) and~(C2) in components.} In this notation, Eqs.~(C1) and~(C2) state that \(u\), \(K\), and \(C\) have period \(h\) and that
\begin{align}
 &u^b_{c_0-i}=-u^a_i,\qquad
 K^b_{c_0-i,c_0-j}=-K^a_{ij},\qquad
 C_{c_0-k,c_0-i}=-C_{ik}^{\mathsf T},
 \label{S:eq:mirror}\\
 &C_{ik}=0\quad\text{if}\quad i+k\equiv c_0\pmod h .
 \label{S:eq:no-partner}
\end{align}
The first two relations express the second term of Eq.~(C1), in which \(\mathcal F_{c_0}\) moves cell \(i\) to \(c_0-i\) and the transposition turns \(\sigma\) into \(\sigma^{\mathsf T}\). The third is Eq.~(C2). The bond \(a_{c_0-k},b_{c_0-i}\) has the same offset \(d=k-i\) as the bond \(a_i,b_k\), and for \(i\equiv s\pmod h\) its residue is \(c_0-d-s=\kappa_d(s)\). The last line is the condition \(C_{d,s}=0\) for \(\kappa_d(s)=s\).

\textit{Sufficiency.} Every center is congruent to \(c_0\) modulo \(h\). By periodicity, Eq.~\eqref{S:eq:mirror} therefore holds with \(c_0\) replaced by any center \(c\). The first two terms of Eq.~\eqref{S:eq:pair} then cancel, as do the last two, and the fields cancel in Eq.~\eqref{S:eq:field}. Bonds between Bell partners vanish by Eq.~\eqref{S:eq:no-partner}. Hence \(H\) annihilates every \(\ket{\Phi_c}\) and every superposition of them. This direction uses only that \(h\) divides \(m\), and it holds for every \(n\).

For example, for \(h=2\) and \(c_0=1\), the term \(J\sum_j(-1)^jX_{a_j}X_{b_j}\) is allowed. On \(\ket{\Phi_c}\), the bonds at cells \(j\) and \(c-j\) both move to \(X_{a_j}X_{a_{c-j}}\), with opposite coefficients because \(c\) is odd.

\textit{A parent annihilates each product separately.} We now turn to necessity. Let \(H\) annihilate \(\ket\psi\propto\sum_c\alpha_c\ket{\Phi_c}\) with all \(\alpha_c\ne0\). We show that \(H\ket{\Phi_c}=0\) for every \(c\). The reason is that different products are almost orthogonal, even after local operators act on them, and their contributions cannot cancel each other.

For one center \(c\), consider the vectors \(P\ket{\Phi_c}\), where \(P\) runs over the identity and all Pauli strings of weight at most two and range at most \(R\). On a Bell-pair product, two such vectors are either orthogonal or equal up to a phase. We can therefore choose an orthonormal basis of their span made of \(O_R(m)\) of these vectors. For different centers, the overlap of two basis vectors is a matrix element of a Pauli string between different products, bounded by \(2^{-m/2}\) by Eq.~\eqref{S:eq:interference}. The Gram matrix of the basis vectors of all \(n\) centers thus differs from the identity by \(O_R(nm2^{-m/2})\) in operator norm. For large \(n\), this is less than one, and the spans for different centers are linearly independent. Since \(H\ket{\Phi_c}\) lies in the span for center \(c\), the equation \(\sum_c\alpha_cH\ket{\Phi_c}=0\) requires \(H\ket{\Phi_c}=0\) for every \(c\). The cancellation equations therefore hold at every center. We now show that they force Eqs.~\eqref{S:eq:mirror} and~\eqref{S:eq:no-partner}.

\textit{Necessity: terms within each sublattice.} The idea is to choose centers at which the \(a\)--\(b\) bonds in Eq.~\eqref{S:eq:pair} are absent. Both of them have the offset \(c-i-j\). For large \(n\), this offset exceeds the range at all but at most \(\lfloor2R/h\rfloor+1\) centers, and there
\begin{equation}
 K^a_{ij}=-K^b_{c-i,c-j} .
 \label{S:eq:K-mirror}
\end{equation}
The pair \(i+h,j+h\) at the center \(c+h\) involves the same matrix \(K^b_{c-i,c-j}\). Choosing \(c\) such that the \(a\)--\(b\) bonds are absent at both centers gives \(K^a_{i+h,j+h}=K^a_{ij}\). Thus \(K^a\) has period \(h\), and so does \(K^b\) by the same argument with the sublattices exchanged. Equation~\eqref{S:eq:K-mirror} then holds at every center, including \(c_0\). The fields obey the corresponding relations directly by Eq.~\eqref{S:eq:field}. The terms on sublattice \(b\) are therefore a reflected and transposed copy of those on sublattice \(a\) with a minus sign, as in the rainbow-scar Hamiltonians of Langlett \textit{et al.} \cite{Langlett2022}.

\textit{Necessity: bonds between the sublattices.} The first two terms of Eq.~\eqref{S:eq:pair} now cancel at every center. With \(k=c-j\), the other two give
\begin{equation}
 C_{c-k,c-i}=-C_{ik}^{\mathsf T}\qquad(c\ne i+k) .
 \label{S:eq:C-mirror}
\end{equation}
At the center \(c+h\), the matrix \(C_{i+h,k+h}\) is related in the same way to the same matrix \(C_{c-k,c-i}\). For \(n\ge3\), we can choose \(c\) such that both relations apply, and hence \(C\) has period \(h\). Equation~\eqref{S:eq:C-mirror} then becomes the last relation of Eq.~\eqref{S:eq:mirror}.

\textit{Necessity: bonds between Bell partners.} Let \(i+k\equiv c_0\pmod h\). Then \(i+k\) is itself a center, at which the bond \(a_i,b_k\) joins Bell partners, and Eq.~\eqref{S:eq:partner} makes \(C_{ik}\) symmetric. On the other hand, \(C_{c_0-k,c_0-i}=C_{ik}\) by periodicity, and Eq.~\eqref{S:eq:mirror} makes \(C_{ik}\) antisymmetric. Hence \(C_{ik}=0\), which is Eq.~\eqref{S:eq:no-partner}. This completes the proof of Theorem~C1.

\subsection{The symmetry class \texorpdfstring{\(\mathcal S\)}{S}}
\label{S:class}

\textit{Proof of Proposition~C2(a).} Commutation with \(T^h\) is equivalent to period \(h\). The spectral reflection \(\Xi=\mathcal P_{c_0}\mathcal K\) combines complex conjugation \(\mathcal K\) in the \(Z\) basis with the exchange \(\mathcal P_{c_0}\) of \(a_j\) and \(b_{c_0-j}\). Since \(\sigma^*=\sigma^{\mathsf T}\), it exchanges \(\sigma\) on \(a_i\) with \(\sigma^{\mathsf T}\) on \(b_{c_0-i}\). The condition \(\Xi H\Xi^{-1}=-H\) is therefore equivalent to Eq.~\eqref{S:eq:mirror}.

Only Eq.~\eqref{S:eq:no-partner} is still missing, and the parities supply it. If \(i+k\equiv c_0\pmod h\), then \(i+k\) is odd, because \(h\) is even and \(c_0\) is odd. The two spins of the bond \(a_i,b_k\) lie in cells of opposite parity, and commutation with \(G_{\rm e}\) and \(G_{\rm o}\) permits only the \(ZZ\) entry of \(C_{ik}\). As shown above, Eq.~\eqref{S:eq:mirror} and periodicity make \(C_{ik}\) antisymmetric, and this entry vanishes. Every member of \(\mathcal S\) therefore has the form of Eq.~(C1). Conversely, every \(H\) of this form has period \(h\) and is odd under \(\Xi\), and it lies in \(\mathcal S\) if it commutes with \(G_{\rm e}\) and \(G_{\rm o}\). This proves part (a).

\textit{Theorem~4: zero modes of \(\mathcal S\).} By the sufficiency part of Theorem~C1, which holds for every \(n\), every member of \(\mathcal S\) annihilates every \(\ket{\Phi_c}\). Since it also commutes with \(G_{\rm e}\), it annihilates every projected product \(\ket{\Phi_{c,g}}\) and hence all \(2n\) states \(\ket{\psi_{\ell,g}}\).

\textit{Theorem~4: converse.} Let \(H\) have one- and two-spin terms of range at most \(R\) and commute with \(G_{\rm e}\) and \(G_{\rm o}\). If \(H\) annihilates a superposition of the products \(\ket{\Phi_c}\) with nonzero amplitudes, it belongs to \(\mathcal S\) by Theorem~C1 and part (a). The same holds if \(H\) annihilates a superposition of the projected products \(\ket{\Phi_{c,g}}\) with nonzero amplitudes, and in particular if it annihilates one of the states \(\ket{\psi_{\ell,g}}\). Such a state is a superposition of the \(2n\) products \(\ket{\Phi_c}\) and \(G_{\rm e}\ket{\Phi_c}\), and the independence argument of Sec.~\ref{S:parent} applies to all of them. At the same center, the two products carry different Bell states, \(\ket{\Phi^+}\) and \(\ket{\Phi^-}\), on each of the \(m\) pairs. Two Pauli strings \(P\) and \(P'\) of weight at most two act on at most four pairs, and \(P\ket{\Phi_c}\) and \(P'G_{\rm e}\ket{\Phi_c}\) are therefore orthogonal for \(m>4\). At different centers, the factor \(G_{\rm e}\) only changes the Pauli string in Eq.~\eqref{S:eq:interference}, and the bound \(2^{-m/2}\) still holds. For large \(n\), \(H\) therefore annihilates every \(\ket{\Phi_c}\) separately, and Theorem~C1 applies. This proves the first two statements of Theorem~4.

\textit{Role of the parities.} Without the parities, the antisymmetric matrices \(C_{ik}\) with \(i+k\equiv c_0\pmod h\) would remain, which Theorem~C1 forbids. For example, for \(h=2\), the term \(\sum_j(X_{a_j}Z_{b_{j+1}}-Z_{a_j}X_{b_{j+1}})\) commutes with \(T\) and is odd under \(\Xi\). On \(\ket{\Phi_c}\), however, two of its bonds join Bell partners. Each of them leaves \(-2iY\) on one site, and the term does not annihilate \(\ket{\Phi_c}\).

\textit{Independent couplings.} The independent couplings of \(\mathcal S\) are the \(Z\) fields and bond matrices of \(K\) for each residue modulo \(h\), and one matrix \(C_{d,s}\) for each pair of residues exchanged by \(\kappa_d\). The parities allow only the \(ZZ\) entry of a bond at odd offsets, and the entries \(XX\), \(XY\), \(YX\), \(YY\), and \(ZZ\) at even offsets. The number of couplings does not depend on \(n\), and the same couplings can therefore be chosen at every size. For \(h=2\) and \(R=2\), there are 29, namely two fields, 12 bond entries of \(K\), and 15 entries of the matrices \(C_{d,s}\).

\textit{Parents outside \(\mathcal S\).} The converse statement of Theorem~4 assumes that \(H\) commutes with the parities, because \(\mathcal S\) does not contain all local parents of \(\ket{\psi_{\ell,g}}\). If \(H\) has the form of Eq.~(C1) and anticommutes with \(G_{\rm e}\), then \(HG_{\rm e}\ket{\Phi_c}=-G_{\rm e}H\ket{\Phi_c}=0\), and \(H\) annihilates every \(\ket{\psi_{\ell,g}}\) as well.

Every term of such an \(H\) anticommutes with \(G_{\rm e}\). Its partner in Eq.~(C1) is, up to sign, its image under \(\Xi\), which exchanges \(G_{\rm e}\) and \(G_{\rm o}\), and every term therefore anticommutes with \(G_{\rm o}\) as well. This excludes fields and leaves only bonds with \(X\) or \(Y\) at both ends that join cells of opposite parity. For \(h=2\) and \(R\le2\), these cells are neighbors. The \(a\)--\(b\) bonds between neighboring cells vanish by Eq.~\eqref{S:eq:no-partner}. The additional parents are therefore the \(XX\), \(XY\), \(YX\), and \(YY\) bonds between neighboring cells of sublattice \(a\), together with their partners on sublattice \(b\). With one coupling for each type of bond and each cell residue, there are eight of them.

\textit{Exact count of all parents.} We checked in several cases that no further parents exist. For \(h=2\) and \(c_0=1\), we computed exactly the space of operators that annihilate a given state and consist of one- and two-spin terms of range at most \(R\), with independent coefficients at every position. At \(N=20\) and \(R=2\), this space has dimension 37 for both \(\ket{\psi_{0,+1}}\) and \(\ket{\psi_{1,-1}}\), which equals the 29 couplings of \(\mathcal S\) plus the eight couplings above. For \(R=1\), the dimension is \(17=9+8\) at both \(N=20\) and \(N=28\). The number of Pauli strings minus the rank modulo a prime of the Gram matrix of the vectors \(P\ket{\psi_{\ell,g}}\) bounds each dimension from above, and explicit operators that annihilate every \(\ket{\Phi_c}\) bound it from below.

\subsection{Translation-invariant members and Eq.~(C3)}
\label{S:tinv}

The members of \(\mathcal S\) that commute with \(T\) itself have period one. Equation~(C2) then makes each matrix \(C_d\) antisymmetric, and the parities leave a single coupling \(v_d\) at each even offset \(d\). Written with Pauli matrices instead of their transposes on sublattice \(b\), the corresponding bonds are \(-v_d(X_{a_j}Y_{b_{j+d}}+Y_{a_j}X_{b_{j+d}})\). For \(R=2\), the translation-invariant members are
\begin{equation}
\begin{split}
 H=\sum_j\Big[&J_0^{z}(Z_{a_j}-Z_{b_j})
 +J_1^{zz}(Z_{a_j}Z_{a_{j+1}}-Z_{b_j}Z_{b_{j+1}})
 +J_2^{zz}(Z_{a_j}Z_{a_{j+2}}-Z_{b_j}Z_{b_{j+2}})\\
 &+J_2^{xx}(X_{a_j}X_{a_{j+2}}-X_{b_j}X_{b_{j+2}})
 +J_2^{yy}(Y_{a_j}Y_{a_{j+2}}-Y_{b_j}Y_{b_{j+2}})\\
 &+J_2^{xy}(X_{a_j}Y_{a_{j+2}}+Y_{b_j}X_{b_{j+2}})
 +J_2^{yx}(Y_{a_j}X_{a_{j+2}}+X_{b_j}Y_{b_{j+2}})\\
 &-\sum_{d=0,\pm2}v_d\,(X_{a_j}Y_{b_{j+d}}+Y_{a_j}X_{b_{j+d}})\Big],
\end{split}
 \label{S:eq:tinv}
\end{equation}
with ten real couplings. They belong to \(\mathcal S\) for every even \(h\) and odd \(c_0\). Equation~(C3) is the special case
\begin{equation}
 J_0^z=B,\qquad J_1^{zz}=J',\qquad (J_2^{xx},J_2^{yy},J_2^{zz})=(J_x,J_y,J_z),\qquad v_0=\lambda,
 \label{S:eq:example-couplings}
\end{equation}
with all other couplings equal to zero. We use this family in Secs.~\ref{S:witness}, \ref{S:count}, and~\ref{S:levels}.

\subsection{Nonintegrability of generic members}
\label{S:witness}

Proposition~C2(b) follows from three lemmas. First, a single member of \(\mathcal S\) without extra conserved quantities suffices (Lemma~\ref{S:lem:example}). Second, at \(J'=\lambda=0\), Eq.~(C3) describes four decoupled subchains, whose only conserved local sums are the identity and the four subchain energies (Lemma~\ref{S:lem:decoupled}). Third, a weak coupling \(J'=\lambda\) between the subchains removes every combination of these energies except the total energy (Lemma~\ref{S:lem:coupled}).

We call a sum of densities supported on \(w\) consecutive cells a width-\(w\) sum. Since it is also a width-\(w'\) sum for every \(w'\ge w\), it suffices to treat \(w\ge R+1\).

\begin{lemma}[One example suffices]
\label{S:lem:example}
Fix the size and a width \(w\ge R+1\). If, for one choice of the couplings of \(\mathcal S\), every conserved width-\(w\) sum lies in \(\spanof\{\id,H\}\), then the same holds for almost every choice.
\end{lemma}

\begin{proof}
The conserved width-\(w\) sums form the kernel of the linear map \(F\mapsto[H,F]\) on the space \(W_w\) of all width-\(w\) sums. This kernel contains \(\id\) and \(H\), and for the given example it has dimension two. The matrix of the map depends polynomially on the couplings, and at the example some minor of order \(\dim W_w-2\) is nonzero. As a polynomial in the couplings, this minor vanishes only on a set of measure zero. Outside this set, the kernel has dimension two as well and is spanned by \(\id\) and \(H\).
\end{proof}

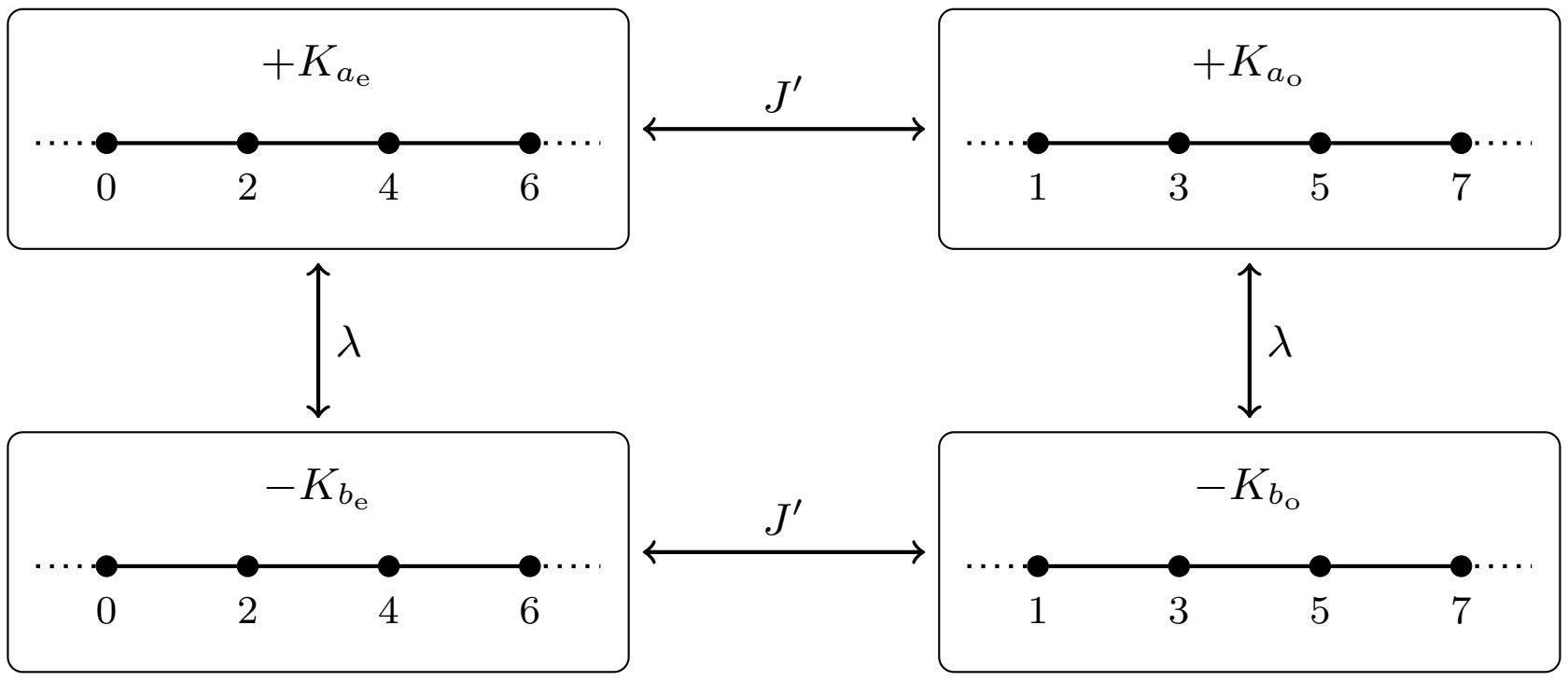
\begin{figure}[h]
\centering
\begin{tikzpicture}
 \subchainbox{0}{3}{\(+K_{a_{\rm e}}\)}{0.7/0,1.7/2,2.7/4,3.7/6}
 \subchainbox{6.6}{3}{\(+K_{a_{\rm o}}\)}{0.7/1,1.7/3,2.7/5,3.7/7}
 \subchainbox{0}{0}{\(-K_{b_{\rm e}}\)}{0.7/0,1.7/2,2.7/4,3.7/6}
 \subchainbox{6.6}{0}{\(-K_{b_{\rm o}}\)}{0.7/1,1.7/3,2.7/5,3.7/7}
 \draw[thick,<->] (4.5,3.85) -- node[above] {\(J'\)} (6.5,3.85);
 \draw[thick,<->] (4.5,0.85) -- node[above] {\(J'\)} (6.5,0.85);
 \draw[thick,<->] (2.2,2.9) -- node[right] {\(\lambda\)} (2.2,1.8);
 \draw[thick,<->] (8.8,2.9) -- node[right] {\(\lambda\)} (8.8,1.8);
\end{tikzpicture}
\caption{The four subchains of Eq.~(C3). Dots are spins, labeled by their cells, and only four cells of each periodic subchain are shown. Lines are the \(XYZ\) bonds between cells \(j\) and \(j+2\), and the sign in front of \(K_\gamma\) is the one with which the subchain energy enters \(H_0\). The bonds \(J'\) join neighboring cells of one sublattice, and the bonds \(\lambda\) join the two spins of a cell.}
\label{S:fig:subchains}
\end{figure}

\textit{The example.} We take the witness of Appendix~C, which is Eq.~(C3) with \(B=1\), \((J_x,J_y,J_z)=(J,2J,3J)\), and \(J'=\lambda=\zeta\), and write it as \(H_\zeta=H_0+\zeta V\). It has range two and lies in \(\mathcal S\) for every \(R\ge2\) (Sec.~\ref{S:tinv}). At \(\zeta=0\), the even (e) and odd (o) cells of each sublattice form four decoupled subchains \(\gamma\in\{a_{\rm e},a_{\rm o},b_{\rm e},b_{\rm o}\}\) of \(m/2\) spins each (Fig.~\ref{S:fig:subchains}), and
\begin{equation}
 H_0=K_{a_{\rm e}}+K_{a_{\rm o}}-K_{b_{\rm e}}-K_{b_{\rm o}},\qquad
 K_\gamma=\sum_{j\in\gamma} Z_j+
 J\sum_{\langle i,j\rangle_\gamma}
       (X_iX_j+2Y_iY_j+3Z_iZ_j),
 \label{S:eq:subchains}
\end{equation}
where \(\langle i,j\rangle_\gamma\) are neighboring sites of the subchain, two cells apart. The subchains are coupled by
\begin{equation}
 V=\sum_j\big[
 Z_{a_j}Z_{a_{j+1}}-Z_{b_j}Z_{b_{j+1}}
 -X_{a_j}Y_{b_j}-Y_{a_j}X_{b_j}\big].
 \label{S:eq:charge-witness}
\end{equation}

\begin{lemma}[Decoupled subchains]
\label{S:lem:decoupled}
Let \(J\ne0\) and \(m\ge2w+4\). Every width-\(w\) sum that commutes with \(H_0\) is a linear combination of \(\id\) and the four subchain energies \(K_\gamma\).
\end{lemma}

\begin{proof}
\textit{Sums on one subchain.} The only conserved local sums that act on a single subchain \(\gamma\) are the identity and the subchain energy \(K_\gamma\). This follows from the theorem of Sanatani, Chiba, and Shiraishi on local conserved quantities of shift-invariant nearest-neighbor spin-\(\tfrac12\) chains, which allows position-dependent densities \cite[Theorem~1 and Sec.~VI]{Sanatani2026}. For supports \(3\le k\le m/4\), half the length of a subchain, the theorem requires nonzero couplings with \(J_X\ne J_Y\) and a nonzero \(Z\) field. The subchain Hamiltonian \(K_\gamma\) meets these conditions for \(J\ne0\), with \(J_X=J\), \(J_Y=2J\), and \(J_Z=3J\). Supports \(k\le2\) are covered because \(|J_X|\), \(|J_Y|\), and \(|J_Z|\) are distinct. A width-\(w\) sum has support at most \(\lceil w/2\rceil\) on a subchain, which is at most \(m/4\) for \(m\ge2w+4\).

\textit{No strings on several subchains.} We call a Pauli string mixed if it acts nontrivially on more than one subchain. We show that a width-\(w\) sum \(F\) conserved by \(H_0\) contains no mixed strings. The idea is that the bond next to the end of a longest mixed string would extend it by one site, and that no other term could cancel the result.

Suppose that \(F\) contains mixed strings. We choose a subchain \(\gamma\) on which one of them acts, and let \(w'\) be the largest width in \(\gamma\) of a mixed string. We fix nontrivial Pauli factors \(Q\) on the other subchains for which this width is attained. Every string with the factors \(Q\) lies in a window of \(w\) cells that contains a cell on which \(Q\) acts. Its support in \(\gamma\) therefore lies in an interval of at most \(w\) sites of \(\gamma\). For \(m\ge2w+4\), the subchain has \(m/2\ge w+2\) sites, and this interval does not close around it.

Within this interval, let \(A\) be the sum of the terms of \(F\) that have the factors \(Q\), width \(w'\) in \(\gamma\), and the leftmost starting site. The commutator of \(A\) with the bond to its left produces strings of width \(w'+1\) in \(\gamma\) with the factors \(Q\). No other commutator produces these strings. Terms of \(H_0\) acting outside \(\gamma\) preserve the width in \(\gamma\), and a bond in \(\gamma\) could produce them only from a string of width \(w'\) that starts one site farther to the left, contrary to the choice of \(A\). The commutator of \(A\) with the bond to its left must therefore vanish. This bond contains all three Pauli matrices on the new endpoint, each multiplied by the same Pauli matrix on the first site of \(A\). Hence \(A\) commutes with all three Pauli matrices on its first site and acts trivially there, which contradicts its width. Mixed strings are therefore absent.

The remaining parts of \(F\) each act on a single subchain. Their commutators with \(H_0\) are supported on different subchains, and each part therefore commutes with its own \(K_\gamma\). By the first part of the proof, it is a combination of \(\id\) and \(K_\gamma\).
\end{proof}

\begin{lemma}[Weakly coupled subchains]
\label{S:lem:coupled}
Let \(w\ge3\) and \(m\ge2w+4\). There is a \(J_0(m)>0\) such that for every \(J\) with \(0<|J|<J_0(m)\) and every sufficiently small \(\zeta\ne0\), each conserved width-\(w\) sum of \(H_\zeta\) lies in \(\spanof\{\id,H_\zeta\}\).
\end{lemma}

\begin{proof}
\textit{Limit of weak coupling.} Suppose instead that there is a sequence \(\zeta_j\to0\) with \(\zeta_j\ne0\) for which \(H_{\zeta_j}\) has a further conserved width-\(w\) sum \(F_j\). We can take \(F_j\) normalized and orthogonal to \(\id\) and \(H_{\zeta_j}\) in the Hilbert--Schmidt inner product. A subsequence of the \(F_j\) converges to a sum \(F_0\) that commutes with \(H_0\), and by Lemma~\ref{S:lem:decoupled},
\begin{equation}
 F_0=q_0\id+\sum_\gamma q_\gamma K_\gamma .
\end{equation}
We show below that \(q_{a_{\rm e}}=q_{a_{\rm o}}=-q_{b_{\rm e}}=-q_{b_{\rm o}}\). Then \(F_0\) lies in \(\spanof\{\id,H_0\}\), which contradicts its unit norm and its orthogonality to \(\id\) and \(H_0\).

\textit{Conditions on the \(q_\gamma\).} We project \([H_{\zeta_j},F_j]=0\) onto a degenerate eigenspace of \(H_0\). The contribution of \(H_0\) drops out. Dividing by \(\zeta_j\) and taking the limit shows that the matrix elements of \([V,F_0]\) vanish within this eigenspace. Let \(\ket{\Psi}\) and \(\ket{\Psi'}\) be two states in it that are products of eigenstates of the four \(K_\gamma\), and let \(f\) and \(f'\) be their eigenvalues under \(F_0\). Then
\begin{equation}
 (f'-f)\mel{\Psi}{V}{\Psi'}=0 .
 \label{S:eq:degenerate-condition}
\end{equation}
Whenever \(V\) connects two such degenerate states, \(F_0\) therefore has the same eigenvalue in both.

\textit{States compared.} Let \(\ket{\phi_0}\) and \(\ket{\phi_1}\) be the eigenstates of \(K_\gamma\) that continue the all-up state and the zero-momentum state with one down spin from \(J=0\). At \(J=0\), the two states are nondegenerate in the zero-momentum sector and have different energies. At fixed \(m\), both continuations therefore exist for \(|J|<J_0(m)\) with some \(J_0(m)>0\). Let \(\ket u\) and \(\ket v\) be two zero-momentum eigenstates of \(K_\gamma\) with different energies, which we choose below.

Table~\ref{S:tab:comparisons} lists the comparisons that we need. In the first two rows, the eigenvalues of \(F_0\) differ by \(q_{a_{\rm e}}+q_{b_{\rm e}}\) or \(q_{a_{\rm o}}+q_{b_{\rm o}}\) times the energy difference of \(\ket{\phi_0}\) and \(\ket{\phi_1}\), and in the third row by \(q_{a_{\rm e}}-q_{a_{\rm o}}\) times that of \(\ket u\) and \(\ket v\). Equation~\eqref{S:eq:degenerate-condition} then gives the last column, and hence the claimed values of the \(q_\gamma\). It remains to show that \(V\) connects the states in each row.

\begin{table}[h]
\caption{Comparisons used in the proof of Lemma~\ref{S:lem:coupled}. In each row, the two listed subchains change their states, and the other two subchains keep theirs. The two products are degenerate because the energies of the two subchains enter \(H_0\) with the signs listed.}
\label{S:tab:comparisons}
\begin{ruledtabular}
\begin{tabular}{lllll}
Subchains & States compared & Signs in \(H_0\) & Connected by & Result\\
\hline
\(a_{\rm e},b_{\rm e}\) & \(\ket{\phi_0}\ket{\phi_0}\) and \(\ket{\phi_1}\ket{\phi_1}\) & opposite & \(-X_{a_j}Y_{b_j}-Y_{a_j}X_{b_j}\) & \(q_{a_{\rm e}}+q_{b_{\rm e}}=0\)\\
\(a_{\rm o},b_{\rm o}\) & \(\ket{\phi_0}\ket{\phi_0}\) and \(\ket{\phi_1}\ket{\phi_1}\) & opposite & \(-X_{a_j}Y_{b_j}-Y_{a_j}X_{b_j}\) & \(q_{a_{\rm o}}+q_{b_{\rm o}}=0\)\\
\(a_{\rm e},a_{\rm o}\) & \(\ket{u}\ket{v}\) and \(\ket{v}\ket{u}\) & equal & \(Z_{a_j}Z_{a_{j+1}}\) & \(q_{a_{\rm e}}=q_{a_{\rm o}}\)\\
\end{tabular}
\end{ruledtabular}
\end{table}

\textit{Terms of \(V\) that contribute.} In each row, only the bonds in the fourth column act on both listed subchains. Every other term of \(V\) leaves at least one of them unchanged. Its matrix element vanishes, because \(\ket{\phi_0}\) and \(\ket{\phi_1}\) are orthogonal, and so are \(\ket u\) and \(\ket v\).

\textit{Comparing the sublattices.} The \(a\)--\(b\) bonds of \(V\) flip one spin on each of the two subchains. They connect \(\ket{\phi_0}\ket{\phi_0}\) and \(\ket{\phi_1}\ket{\phi_1}\) with nonzero amplitude at \(J=0\) and, by continuity, for \(|J|<J_0(m)\) with \(J_0(m)\) small enough.

\textit{Comparing even and odd cells.} By translation invariance, \(\langle v|Z_j|u\rangle\) does not depend on the subchain site, and the \(ZZ\) bonds of \(V\) on sublattice \(a\) connect \(\ket u\ket v\) and \(\ket v\ket u\) with matrix element \(m|\langle v|Z_j|u\rangle|^2\). We can choose \(\ket u\) and \(\ket v\) such that this is nonzero, because the subchain magnetization does not commute with \(K_\gamma\) in the zero-momentum sector. Indeed, the unequal \(XX\) and \(YY\) coefficients give this commutator a nonzero action on the all-up state.
\end{proof}

\textit{Proof of Proposition~C2(b).} Let \(R\ge2\) and \(w\ge R+1\). For each size with \(m\ge2w+4\), Lemma~\ref{S:lem:coupled} provides an example, and Lemma~\ref{S:lem:example} extends its conclusion to almost every choice of couplings. The countable union of the exceptional sets over all sizes and widths also has measure zero. The size threshold \(m\ge2w+4\) does not depend on the couplings. The values of \(J\) and \(\zeta\) in the example may depend on the size and width, while the full-measure conclusion concerns couplings chosen once for the entire size sequence. Finally, the interactions connect the whole ring for almost every choice, since this fails only when connecting bond coefficients vanish. This completes the proof of Proposition~C2 and of Theorem~4.

%=====================================================================
\section{Number of zero modes}
\label{S:count}

In this section, we ask how many other zero modes share the quantum numbers of each explicit state \(\ket{\psi_{\ell,g}}\). We derive a lower bound on the number of zero modes in each symmetry sector. Exact computations at \(N=12\) and \(20\) show that generic couplings attain this bound in every sector listed in Table~\ref{S:tab:multiplicity}. We then explain the origin of the extra zero modes of Eq.~(C3) and examine the role of the spectral reflection.

\subsection{Symmetry sectors}
\label{S:count-sectors}

\textit{Pairing of energies.} Since \(\Xi T\Xi^{-1}=T^{-1}\) and \(\Xi\) is antiunitary, \(\Xi\) maps each eigenspace of \(T\) onto itself, and hence each eigenspace of \(T^h\). It exchanges \(G_{\rm e}\) and \(G_{\rm o}\) and therefore preserves each sector with \(G_{\rm e}=G_{\rm o}=g\). Within such a sector, it maps the eigenspace at energy \(E\) onto the eigenspace at \(-E\). Nonzero energies thus come in pairs, and the number of zero modes in the sector has the same parity as its dimension.

\textit{General members of \(\mathcal S\).} We label the sectors of \(T^h\) by an integer \(q\) modulo \(n\), with eigenvalue \(\ee^{2\pi iq/n}\). The state \(\ket{\psi_{\ell,g}}\) lies in the sector \(q\equiv2\ell\pmod n\). For \(h=2\) and \(R=2\), general members have the terms of Eq.~(C1) with coefficients that depend on \(j\bmod2\), 29 in all (Sec.~\ref{S:class}).

\textit{Translation-invariant members.} For \(h=2\), we also consider the translation-invariant members of Eq.~\eqref{S:eq:tinv}, which commute with \(T\) itself. We use \(R=2\) in all computations. We label their finer sectors by an integer \(q'\) modulo \(m\), with \(T\) eigenvalue \(\ee^{2\pi iq'/m}\). A translation by one cell moves the center by two, that is, \(r\mapsto r+1\), and exchanges \(G_{\rm e}\) with \(G_{\rm o}\). It thus preserves the sectors with \(G_{\rm e}=G_{\rm o}\) and gives \(T\ket{\psi_{\ell,g}}=\ee^{2\pi i\ell/n}\ket{\psi_{\ell,g}}\). Hence \(\ket{\psi_{\ell,g}}\) lies in the sector \(q'=2\ell\).

For fixed \(g\), each \(T^2\) sector labeled by \(q\) splits into two \(T\) sectors with labels \(q'=q\) and \(q'=q+n\). Since \(n\) is odd, exactly one of these labels is even, and the explicit state lies in that sector.

\subsection{Lower bound}
\label{S:count-bound}

Since nonzero energies come in pairs, every sector of odd dimension contains at least one zero mode. In a sector of even dimension, the presence of an explicit zero mode guarantees a second, linearly independent zero mode.

\begin{proposition}[Symmetry lower bound]
\label{S:prop:count}
Let \(H\in\mathcal S\) and \(g=\pm1\).
\begin{enumerate}
\item[(a)] In every sector with fixed \(T^h\) eigenvalue and \(G_{\rm e}=G_{\rm o}=g\), the number of zero modes of \(H\) has the same parity as the sector dimension. If \(h=2\) and \(H\) commutes with \(T\), the same holds in every sector with fixed \(T\) eigenvalue and \(G_{\rm e}=G_{\rm o}=g\).
\item[(b)] The dimension of every sector of \(T^h\) with \(G_{\rm e}=G_{\rm o}=g\) is divisible by four. Hence, for \(m>2R\), \(H\) has at least two zero modes in the sector of each \(\ket{\psi_{\ell,g}}\), namely the explicit state and at least one partner.
\item[(c)] Let \(h=2\) and let \(H\) commute with \(T\). The sector with \(T\) eigenvalue \(\ee^{2\pi iq'/m}\) and \(G_{\rm e}=G_{\rm o}=g\) has odd dimension if and only if \(\gcd(n,q')=n/\operatorname{rad}(n)\), where \(\operatorname{rad}(n)\) is the product of the distinct primes that divide \(n\) and \(\gcd(n,0)=n\).
\end{enumerate}
\end{proposition}

\begin{proof}
Part (a) was shown in Sec.~\ref{S:count-sectors}. For parts (b) and (c), we obtain the sector dimensions by counting the computational basis states that a translation leaves fixed.

\textit{Part (b): sector dimension.} Let \(P_g\) project onto \(G_{\rm e}=G_{\rm o}=g\). The sector with \(T^h\) eigenvalue \(\ee^{2\pi iq/n}\) has dimension
\begin{equation}
 \Omega_q=\frac1n\sum_{t=0}^{n-1}\ee^{-2\pi iqt/n}\operatorname{Tr}(T^{ht}P_g).
\end{equation}
Since \(T^{ht}\) permutes the computational basis, the trace counts the basis states with \(G_{\rm e}=G_{\rm o}=g\) that \(T^{ht}\) fixes. Such a state repeats with a period of \(h\gcd(n,t)\) cells, and this period occurs an odd number of times around the ring. The parity \(G_{\rm e}\) then fixes the parity of the bits on the even cells of one period, and \(G_{\rm o}\) that on the odd cells. The two conditions are independent, which gives \(2^{2h\gcd(n,t)-2}\) states and
\begin{equation}
 \Omega_q=\frac1n\sum_{t=0}^{n-1}\ee^{-2\pi iqt/n}\,2^{2h\gcd(n,t)-2}.
 \label{S:eq:sector-dim}
\end{equation}

\textit{Part (b): divisibility by four.} The sum \(\sum_t\ee^{-2\pi iqt/n}2^{2h\gcd(n,t)-4}\) is an algebraic integer equal to the rational number \(n\Omega_q/4\), and it is therefore an integer. As \(n\) is odd, \(\Omega_q\) is divisible by four. By part (a), the number of zero modes in the sector is then even. For \(m>2R\), \(\ket{\psi_{\ell,g}}\) is one of them by Theorem~4, and its sector thus contains at least two.

\textit{Part (c): sector dimension.} Let \(\Omega'_{q'}\) denote the dimension of the sector with \(T\) eigenvalue \(\ee^{2\pi iq'/m}\) and \(G_{\rm e}=G_{\rm o}=g\). As before,
\begin{equation}
 \Omega'_{q'}=\frac1m\sum_{t=0}^{m-1}\ee^{-2\pi iq't/m}f(\gcd(m,t)),
 \qquad
 f(d)=\begin{cases}2^{2d-2},& d\ \text{even},\\ 2^{2d-1},& d\ \text{odd},\end{cases}
\end{equation}
where \(f(d)\) is the number of basis states with \(G_{\rm e}=G_{\rm o}=g\) that repeat with a period of \(d=\gcd(m,t)\) cells. For even \(d\), the period occurs an odd number \(m/d\) of times, and the two parity conditions are independent. For odd \(d\), the even cells and the odd cells each pass through every position in the period an odd number \(n/d\) of times. Hence \(G_{\rm e}=G_{\rm o}\) on these states, and only one condition remains.

\textit{Part (c): parity of the dimension.} Since \(n\) is odd and \(m=2n\),
\begin{equation}
 \Omega'_{q'}\equiv n\Omega'_{q'}=\sum_{t=0}^{m-1}\ee^{-2\pi iq't/m}\,\frac{f(\gcd(m,t))}2\pmod2 .
\end{equation}
Grouping the terms by \(d=\gcd(m,t)\), we obtain an integer in each group because the phases form a Ramanujan sum \(c_{m/d}(q')\). Since \(f(d)/2\) is even for all \(d>1\) and \(f(1)/2=1\), only the terms with \(\gcd(m,t)=1\) contribute modulo two. Their sum is given by
\begin{equation}
 c_m(q')=\mu(m/s)\,\frac{\varphi(m)}{\varphi(m/s)},\qquad s=\gcd(m,q'),
\end{equation}
where \(\mu\) is the M\"obius function and \(\varphi\) is Euler's totient function. Hence \(\Omega'_{q'}\equiv c_m(q')\pmod2\).

Let \(\bar s=\gcd(n,q')\). Since \(m=2n\) with \(n\) odd, \(\varphi(m)=\varphi(n)\), and \(c_m(q')=\pm\mu(n/\bar s)\varphi(n)/\varphi(n/\bar s)\) for every \(q'\). For \(c_m(q')\) to be odd, \(n/\bar s\) must be square-free, since otherwise the M\"obius function vanishes. Each prime \(p\) dividing \(n\) but not \(n/\bar s\) contributes an even factor \(p-1\) to the ratio of totients. Thus \(n/\bar s\) must equal \(\operatorname{rad}(n)\), in which case the ratio is the odd integer \(n/\operatorname{rad}(n)\).
\end{proof}

\textit{Translation-invariant members at prime \(n\).} For prime \(n\), the criterion in part (c) holds exactly for \(q'\notin\{0,n\}\). The sectors then fall into four groups.
\begin{enumerate}
\item[(i)] The sector \(q'=0\) has even dimension, and \(\ket{\psi_{0,g}}\) has at least one partner.
\item[(ii)] The sector of \(\ket{\psi_{\ell,g}}\) with \(\ell\ne0\) has odd dimension, and symmetry requires no zero mode in it besides \(\ket{\psi_{\ell,g}}\).
\item[(iii)] Each sector with odd \(q'\ne n\) contains no explicit state but has odd dimension. It therefore contains at least one zero mode.
\item[(iv)] The sector \(q'=n\), where \(T=-1\), requires no zero mode.
\end{enumerate}

For prime \(n\) and \(\ell\ne0\), cases (ii) and (iii) thus account for the two zero modes required by part (b). The explicit state lies in the sector \(q'=2\ell\), while the other \(T\) sector, \(q'\equiv2\ell+n\pmod{2n}\), contains at least one partner.

\textit{Composite \(n\).} For composite \(n\), the criterion fails for some \(\ell\ne0\). For example, for \(n=9\) it fails for \(\ell\in\{1,2,4,5,7,8\}\), and those sectors require a partner of \(\ket{\psi_{\ell,g}}\).

\subsection{Exact computation}
\label{S:count-computation}

We computed the exact number of zero modes in every sector with \(G_{\rm e}=G_{\rm o}\) for \(h=2\), \(c_0=1\), and \(R=2\), at \(N=12\) and \(N=20\). Table~\ref{S:tab:multiplicity} lists the results, which we discuss in Sec.~\ref{S:count-results}.

\begin{table}[h]
\caption{Number of zero modes in the sectors with \(G_{\rm e}=G_{\rm o}=g\), for \(h=2\), \(c_0=1\), and \(R=2\), with sector dimensions in parentheses. General members of \(\mathcal S\) are resolved by the eigenvalue \(\ee^{2\pi iq/n}\) of \(T^2\), and translation-invariant members by the eigenvalue \(\ee^{2\pi iq'/m}\) of \(T\). The lower bounds follow from Proposition~\ref{S:prop:count}. For translation-invariant members, the prime-\(n\) case applies at both sizes. The numbers of zero modes are exact. Both values of \(g\) and two independent draws of integer couplings give the same numbers.}
\label{S:tab:multiplicity}
\begin{ruledtabular}
\begin{tabular}{lcccc}
Sector & Explicit state in the sector & Lower bound & \(N=12\) (\(n=3\)) & \(N=20\) (\(n=5\))\\
\hline
\multicolumn{5}{l}{General members, \(T^2=\ee^{2\pi iq/n}\)}\\
\(q=0\) & \(\ket{\psi_{0,g}}\) & 2 & 2 (344) & 2 (52\,432)\\
\(q\ne0\) & \(\ket{\psi_{\ell,g}}\) with \(2\ell\equiv q\) mod \(n\) & 2 & 2 (340) & 2 (52\,428)\\
\multicolumn{5}{l}{Translation-invariant members, \(T=\ee^{2\pi iq'/m}\)}\\
\(q'=0\) & \(\ket{\psi_{0,g}}\) & 2 & 2 (178) & 2 (26\,268)\\
even \(q'\ne0\) & \(\ket{\psi_{q'/2,g}}\) & 1 & 1 (175) & 1 (26\,265)\\
odd \(q'\ne n\) & none & 1 & 1 (165) & 1 (26\,163)\\
\(q'=n\) (\(T=-1\)) & none & 0 & 0 (166) & 0 (26\,164)\\
\end{tabular}
\end{ruledtabular}
\end{table}

\textit{Couplings.} All coefficients allowed in \(\mathcal S\), 29 in general and 10 for translation-invariant members, were drawn as independent random integers with magnitudes from 1 to 50. Table~\ref{S:tab:couplings} lists the translation-invariant draws.

\textit{Upper bound from modular arithmetic.} Floating-point diagonalization cannot distinguish an exact zero from a very small energy. We therefore computed matrix ranks exactly in modular arithmetic. In the basis of unnormalized sums over translation orbits of computational basis states, the sector matrices have entries in \(\mathbb Z[i,\ee^{2\pi i/m}]\). Each such matrix is similar to the Hermitian sector block and has the same rank. We mapped these matrices to the finite field \(\mathbb F_p\) with \(p=33\,554\,341\equiv1\pmod{60}\), which contains \(i\) and the required roots of unity. Since this map is a ring homomorphism, the rank over \(\mathbb F_p\) cannot exceed the rank over \(\mathbb C\). The kernel dimension over \(\mathbb F_p\) is therefore an upper bound on the number of zero modes.

\textit{Computing the ranks.} At \(N=12\), we computed the rank over \(\mathbb F_p\) by Gaussian elimination in every sector. At \(N=20\), the sectors have up to 52\,432 states. Here we appended \(b\) random rows and columns to each sector matrix, with \(b\) equal to the lower bound of Proposition~\ref{S:prop:count}, and certified with Wiedemann's method \cite{Wiedemann1986} that the enlarged matrix is invertible over \(\mathbb F_p\). The certificate is a Berlekamp--Massey recurrence of full degree with nonzero constant term. The sector then has at most \(b\) zero modes.

\subsection{Results and conjecture}
\label{S:count-results}

\textit{The lower bound is attained.} In every sector of Table~\ref{S:tab:multiplicity}, the upper bound from the computation coincides with the lower bound of Proposition~\ref{S:prop:count}. Whenever the bound is attained, the sector matrix has the largest possible rank. At least one minor of this order is therefore nonzero for the chosen couplings. Since this minor is a polynomial in the couplings, it vanishes only on a set of measure zero. Thus almost every choice of couplings attains the bound at that size.

\textit{Sectors with \(G_{\rm e}\ne G_{\rm o}\).} These sectors hold no explicit state. At \(N=12\), they have full rank over \(\mathbb F_p\) and thus contain no zero modes. We did not compute them at \(N=20\).

\textit{Check.} Floating-point diagonalization of all sectors at \(N=12\) reproduces the spectrum of the full Hamiltonian to within \(2\times10^{-11}\).

\textit{Conjecture.} These results lead us to conjecture the following for \(R\ge2\) and every size with \(m>2R\). For generic couplings in \(\mathcal S\), the number of zero modes in every sector with fixed \(T^h\) eigenvalue and \(G_{\rm e}=G_{\rm o}\) equals the lower bound of Proposition~\ref{S:prop:count}. At \(h=2\), the same holds for generic translation-invariant members in every sector with fixed \(T\) eigenvalue and \(G_{\rm e}=G_{\rm o}\). Each of these sectors would then contain at most two zero modes, and for generic couplings in \(\mathcal S\) the total number of zero modes in these sectors would be \(2N/h\).

\subsection{Extra zero modes of Eq.~(C3)}
\label{S:count-extra}

In Sec.~\ref{S:witness}, we used the family of Eq.~(C3) to prove nonintegrability for generic members of \(\mathcal S\). Two additional symmetries of this family enforce exponentially many zero modes for all real couplings. We show how these symmetries constrain the number of zero modes and how couplings allowed in \(\mathcal S\) lift the extra degeneracy at \(N=12\).

\textit{Two further symmetries.} The Hamiltonians of Eq.~(C3) anticommute with two unitaries beyond the symmetries of \(\mathcal S\). The first is \(\Pi Z_a\), where \(\Pi\) exchanges \(a_j\) and \(b_j\) and \(Z_a=\prod_jZ_{a_j}\). The second is \(\mathcal P_{c_0}Z_b\) with \(Z_b=\prod_jZ_{b_j}\), the product of \(\Xi\) and the antiunitary symmetry \(Z_b\mathcal K\) of Eq.~(C3). For \(G_{\rm e}=G_{\rm o}=g\), both unitaries square to \(Z_aZ_b=G_{\rm e}G_{\rm o}=1\). Since they exchange the eigenspaces at energies \(E\) and \(-E\), only zero modes contribute to their traces. In every sector that such a unitary preserves, the number of zero modes is therefore at least the modulus of its trace \cite{SchecterIadecola2018}.

\textit{Lower bound from \(\mathcal P_{c_0}Z_b\).} The trace of \(\mathcal P_{c_0}Z_b\) receives contributions only from the computational basis states with equal bits on \(a_j\) and \(b_{c_0-j}\) for all \(j\). On these states, \(Z_b\), \(G_{\rm e}\), and \(G_{\rm o}\) all equal the parity of sublattice \(a\). The sector with \(G_{\rm e}=G_{\rm o}=g\) contains \(2^{m-1}\) of them, each of which contributes \(g\), and it therefore contains at least \(2^{m-1}\) zero modes.

\textit{Distribution over the sectors of \(T\).} The unitary \(\mathcal P_{c_0}Z_b\) reverses \(T\), and only the sectors with \(T=\pm1\) contribute to its trace. The two contributions are equal. To see this, insert one translation \(T\) into the trace. The states that contribute then have equal bits on sites in cells of equal parity, which gives \(G_{\rm e}=G_{\rm o}=1\), while \(Z_b\) takes both signs equally often. The trace with this insertion vanishes, and it is the difference of the two contributions. Each of the two sectors therefore contains at least \(2^{m-2}\) zero modes, which is 16 at \(N=12\). The first unitary \(\Pi Z_a\) commutes with \(T\) and gives a bound in every sector of \(T\). At \(N=12\), its trace has modulus 6 for \(q'=0\) and \(3\), and 5 for all other \(q'\). The larger of the two bounds is 16 for \(q'=0\) and \(3\) and 5 otherwise, and it equals the number of zero modes of Eq.~(C3) in the first row of Table~\ref{S:tab:extra}.

\textit{Lifting the extra degeneracy.} In the family of Eq.~\eqref{S:eq:tinv}, adding couplings \(v_2\ne v_{-2}\) to Eq.~(C3) breaks the first symmetry, because \(\Pi\) exchanges the offsets \(2\) and \(-2\), and preserves the second. Adding \(J_2^{xy}\) breaks both. Its terms are odd under \(Z_b\mathcal K\), and \(\Pi\) maps them to the terms of \(J_2^{yx}\). Table~\ref{S:tab:extra} shows the effect at \(N=12\). With both additions, the number of zero modes equals the lower bound of Proposition~\ref{S:prop:count} in every sector with \(G_{\rm e}=G_{\rm o}\). Either addition alone leaves more zero modes in some of these sectors. For \(v_2\ne v_{-2}\), the second symmetry requires them. With \(J_2^{xy}\) alone, the numbers equal the moduli of the traces of \(\Pi Z_a\), although this symmetry is broken, and we have not identified the operator responsible for them.

\begin{table}[h]
\caption{Exact numbers of zero modes of Eq.~(C3) and three extensions at \(N=12\), for \(h=2\) and \(c_0=1\), in the sectors with \(T=\ee^{2\pi iq'/6}\) and \(G_{\rm e}=G_{\rm o}=g\). Both values of \(g\) give the same numbers. The couplings are \(B=1\), \((J_x,J_y,J_z)=(3,6,9)\), and \(J'=\lambda=5\), with the additions \(v_2=7\) and \(v_{-2}=-4\) or \(J_2^{xy}=3\). The rank modulo a prime (Sec.~\ref{S:count-computation}) bounds the numbers from above, and exactly verified kernel vectors over \(\mathbb Q(\ee^{\pi i/6})\) bound them from below. The last row is the lower bound of Proposition~\ref{S:prop:count}. The sectors with \(G_{\rm e}\ne G_{\rm o}\) have full rank and contain no zero modes.}
\label{S:tab:extra}
\begin{ruledtabular}
\begin{tabular}{lcccc}
Hamiltonian & \(q'=0\) & \(q'=1,5\) & \(q'=2,4\) & \(q'=3\)\\
\hline
Eq.~(C3) & 16 & 5 & 5 & 16\\
Eq.~(C3) with \(v_{\pm2}\) & 16 & 1 & 1 & 16\\
Eq.~(C3) with \(J_2^{xy}\) & 6 & 5 & 5 & 6\\
Eq.~(C3) with \(v_{\pm2}\) and \(J_2^{xy}\) & 2 & 1 & 1 & 0\\
Lower bound & 2 & 1 & 1 & 0\\
\end{tabular}
\end{ruledtabular}
\end{table}

\subsection{Role of the spectral reflection}
\label{S:count-reflection}

The additional couplings in Table~\ref{S:tab:extra} preserve the spectral reflection and all the explicit zero modes. For \(h=2\), we show that an arbitrarily weak perturbation that breaks the spectral reflection can remove every zero mode in the sectors with \(G_{\rm e}=G_{\rm o}\). Consider the coupling \(\tau V_{zz}\) with
\begin{equation}
 V_{zz}=\sum_j Z_{a_j}Z_{b_j},
\end{equation}
which commutes with translation and both parities but violates the spectral reflection.

\textit{\(V_{zz}\) has no zero eigenvalue.} In the sector \(G_{\rm e}G_{\rm o}=1\), the number of cells whose two \(Z\) eigenvalues have product \(-1\) is even. The eigenvalues of \(V_{zz}\) there are therefore \(2n-4u\) with integer \(u\), and none of them vanishes because \(n\) is odd. Hence the restriction of \(V_{zz}\) to any parity and momentum sector with \(G_{\rm e}=G_{\rm o}\) is invertible.

\textit{Consequence for \(H+\tau V_{zz}\).} The determinant of \(H+\tau V_{zz}\) in each such sector is a polynomial in \(\tau\) with nonzero leading coefficient. Its roots form a finite set at any size, and their union over all sizes and sectors is countable. For every \(\tau\) outside this countable set, in particular for arbitrarily small such \(\tau\), these sectors contain no zero modes at any size.

\begin{table}[h]
\caption{Couplings of the translation-invariant members of Eq.~\eqref{S:eq:tinv} used in Secs.~\ref{S:count} and~\ref{S:levels}. The first two integer draws are those of Table~\ref{S:tab:multiplicity}. The Gaussian draws are rounded to three decimals here and were used at full precision.}
\label{S:tab:couplings}
\begin{ruledtabular}
\begin{tabular}{lrrrrrrrrrr}
Draw & \(J_0^{z}\) & \(J_1^{zz}\) & \(J_2^{zz}\) & \(J_2^{xx}\) & \(J_2^{yy}\) & \(J_2^{xy}\) & \(J_2^{yx}\) & \(v_{-2}\) & \(v_0\) & \(v_2\)\\
\hline
Integer 1 & \(-38\) & \(9\) & \(21\) & \(-12\) & \(-7\) & \(1\) & \(13\) & \(-19\) & \(43\) & \(-15\)\\
Integer 2 & \(41\) & \(-9\) & \(-27\) & \(19\) & \(48\) & \(8\) & \(-32\) & \(-38\) & \(-39\) & \(-44\)\\
Integer 3 & \(43\) & \(4\) & \(45\) & \(-1\) & \(39\) & \(-20\) & \(42\) & \(-15\) & \(18\) & \(-3\)\\
Gaussian 1 & \(1.624\) & \(-0.612\) & \(1.745\) & \(-0.528\) & \(-2.302\) & \(-1.073\) & \(0.865\) & \(-0.761\) & \(0.319\) & \(-0.249\)\\
Gaussian 2 & \(-0.417\) & \(-0.056\) & \(0.503\) & \(-2.136\) & \(-0.842\) & \(1.640\) & \(-1.793\) & \(-1.245\) & \(-1.058\) & \(-0.909\)\\
Gaussian 3 & \(1.789\) & \(0.437\) & \(-0.083\) & \(0.096\) & \(-0.355\) & \(-1.863\) & \(-0.277\) & \(-0.627\) & \(-0.044\) & \(-0.477\)\\
\end{tabular}
\end{ruledtabular}
\end{table}

%=====================================================================
\section{Level statistics}
\label{S:levels}

In this section, we show that the level statistics of members of \(\mathcal S\) agree with those of the Gaussian unitary ensemble, consistent with the nonintegrability established in Theorem~4. We consider \(h=2\), \(c_0=1\), and \(R=2\) at \(N=20\), in the sectors of Sec.~\ref{S:count}.

\textit{Translation-invariant members.} For the Hamiltonians of Eq.~\eqref{S:eq:tinv}, we used the six choices of the ten couplings in Table~\ref{S:tab:couplings}. Three are draws of independent random integers as in Sec.~\ref{S:count}, the first two of which are those of Table~\ref{S:tab:multiplicity}. The other three are draws of independent Gaussian numbers with zero mean and unit variance. For the first integer and the first Gaussian draw, we computed the sectors \(q'=0,\dots,5\) with \(g=+1\) and the sector \(q'=1\) with \(g=-1\). For the other four draws, we computed the sectors \(q'=1,\dots,4\) with \(g=+1\). Each of these sectors has about 26\,200 states.

\textit{General members.} We drew the 29 couplings once as integers, which gives the first draw of Table~\ref{S:tab:multiplicity}, and once as Gaussian numbers. For each draw, we computed the two sectors with \(q=1\) and \((G_{\rm e},G_{\rm o})=(+1,+1)\) or \((+1,-1)\), with 52\,428 states each.

\textit{Ratio of level spacings.} We diagonalized each sector completely in double precision and used all of its levels, with no energy window. As a check, the sum of the eigenvalues and the sum of their squares reproduce the traces of the sector block and of its square. In a sector with \(G_{\rm e}=G_{\rm o}\), the spectral reflection pairs every energy \(E\) with \(-E\) (Sec.~\ref{S:count-sectors}), and we kept only the positive energies. From consecutive level spacings \(s_k\), we formed the ratios \cite{OganesyanHuse2007}
\begin{equation}
 \tilde r_k=\frac{\min(s_k,s_{k+1})}{\max(s_k,s_{k+1})} .
\end{equation}
Their mean is \(2\ln2-1\approx0.386\) for uncorrelated levels, and about \(0.531\) and \(0.600\) for the Gaussian orthogonal and unitary ensembles (GOE and GUE) \cite{Atas2013}. Since \(\Xi\) anticommutes with \(H\), it does not act as a time-reversal symmetry within a sector.

\begin{figure}[t]
\centering
\includegraphics[width=\linewidth]{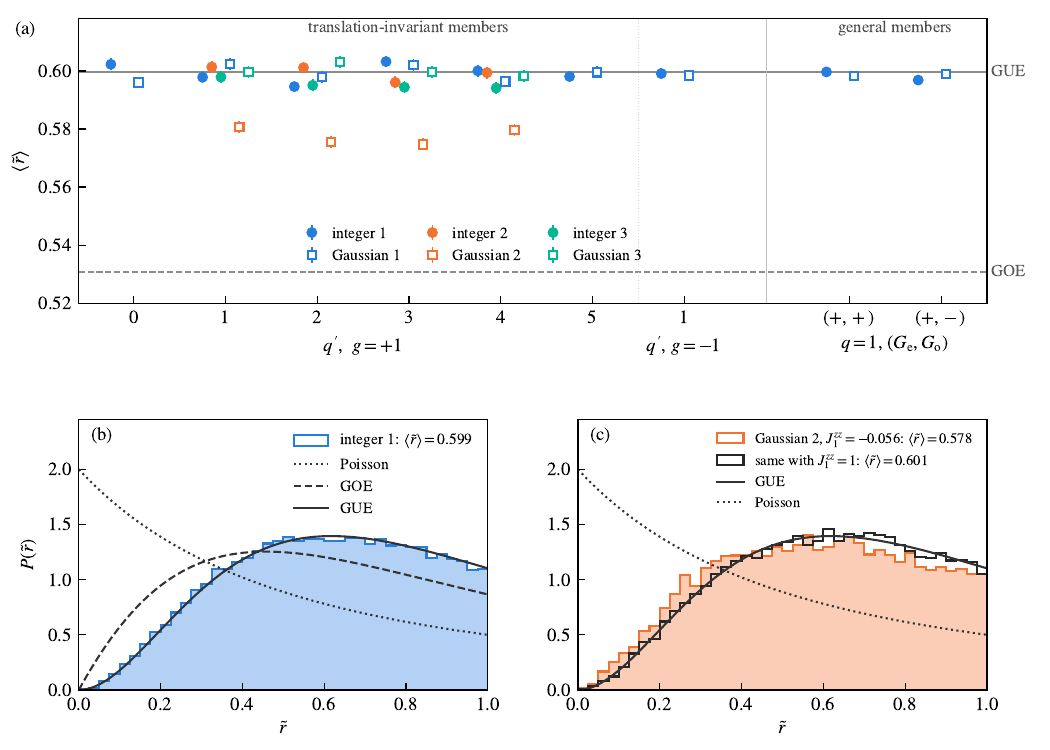}
\caption{Level statistics of members of \(\mathcal S\) with \(h=2\), \(c_0=1\), and \(R=2\) at \(N=20\). (a) Mean ratio \(\langle\tilde r\rangle\) of consecutive level spacings in each computed sector, for the six translation-invariant draws of Table~\ref{S:tab:couplings} and for one integer and one Gaussian draw of general members. Translation-invariant sectors are labeled by \(q'\) and \(g\), and general ones by \((G_{\rm e},G_{\rm o})\) at \(q=1\). Filled circles are integer draws and open squares Gaussian draws. Error bars are standard errors of the mean. The horizontal lines mark the GUE and GOE values, and the value \(0.386\) for uncorrelated levels lies below the range shown. (b) Distribution of \(\tilde r\) for the first integer draw of translation-invariant members, pooled over its seven sectors, with the forms of Ref.~\cite{Atas2013} for uncorrelated levels (Poisson), the GOE, and the GUE. (c) Distribution of \(\tilde r\) for the second Gaussian draw in the sectors \(q'=1\) and \(2\), with its drawn coupling \(J_1^{zz}=-0.056\) (filled) and with \(J_1^{zz}=1\) and all other couplings unchanged (black line), together with the GUE and Poisson forms.}
\label{S:fig:levels}
\end{figure}

\textit{Results.} Figure~\ref{S:fig:levels}(a) shows the mean ratio \(\langle\tilde r\rangle\) in every computed sector. Except for the second Gaussian draw, discussed below, all sectors give values between 0.594 and 0.604. Pooled over these sectors, the translation-invariant members give \(\langle\tilde r\rangle=0.5988\pm0.0004\) and the general members \(0.5983\pm0.0006\), both close to the GUE value \(0.5996\) \cite{Atas2013}. Figure~\ref{S:fig:levels}(b) shows that the distribution of \(\tilde r\) for the first integer draw follows the GUE form.

\textit{Special sectors.} The sectors \(q'=0\) and \(q'=n\), with momenta \(0\) and \(\pi\), behave like the others, although Chiba and Yoneta avoided such sectors to exclude accidental symmetries \cite{ChibaYoneta2024}. The same holds for the sector with \(g=-1\) and for the sector with \(G_{\rm e}\ne G_{\rm o}\), which the spectral reflection does not map to itself.

\textit{The second Gaussian draw.} This draw gives \(\langle\tilde r\rangle\) between 0.575 and 0.581 in its four sectors, because its even and odd cells are nearly decoupled. In Eq.~\eqref{S:eq:tinv}, only the terms with \(J_1^{zz}\) join neighboring cells, while all other terms act within a cell or join cells \(j\) and \(j\pm2\), which have the same parity. At \(J_1^{zz}=0\), the parts of \(H\) on the even and on the odd cells therefore commute, and each is conserved. The second Gaussian draw has \(J_1^{zz}=-0.056\), whereas the root mean square of its ten couplings is 1.2.

\textit{Varying \(J_1^{zz}\).} Changing this one coupling supports the explanation. With \(J_1^{zz}=1\) and the other nine couplings unchanged, the sectors \(q'=1\) and \(q'=2\) give \(0.599\) and \(0.603\). Figure~\ref{S:fig:levels}(c) compares the two distributions and shows that the drawn coupling leaves more weight at small \(\tilde r\), that is, weaker level repulsion. Conversely, setting \(J_1^{zz}=0.05\) in the first Gaussian draw lowers its values in these two sectors from \(0.602\) and \(0.598\) to \(0.567\) and \(0.570\). The low values of the second Gaussian draw thus reflect two nearly decoupled halves at this size.

%=====================================================================
\section{Known zero modes of the transverse-field \texorpdfstring{\(XY\)}{XY} chain and lattice}
\label{S:known}

In this section, we show that known zero modes of the transverse-field \(XY\) chain and of a two-dimensional \(XY\) lattice are Bell-pair products whose translates pair every spin with a different partner, as stated in the discussion of the main text. If a mirror-pair product is an exact zero mode of a translation-invariant Hamiltonian, so is each of its translates. In both examples below, translates with different centers share no pair. Their superpositions are therefore zero modes of the original models and obey the marginal bounds of Sec.~\ref{S:marginals}.

\textit{\(XY\) chain: zero modes.} Antipin and Sengupta construct mirror-pair eigenstates of the periodic transverse-field \(XY\) chain of length \(N=2m\), with \(XX\) and \(YY\) couplings \(J_x\) and \(J_y\) \cite[Sec.~IV\,D, Eqs.~(114)--(121)]{AntipinSengupta2026}. Their Bell states alternate along the chain. As a result, the bulk terms on opposite sides of the folded chain cancel when operators are moved through the Bell pairs. This cancellation also allows mirror-symmetric inhomogeneous couplings. For even \(m\), zero energy requires equal sums \(J_x+J_y\) on the two bonds bisected by the mirror axis, which homogeneous couplings satisfy. For odd \(m\), the homogeneous chain gives these states nonzero energy unless \(J_x=-J_y\). We therefore take \(N\) divisible by four.

\textit{\(XY\) chain: translates.} In site coordinates, the pairing is the reflection \(x\mapsto c_{\rm site}-x\bmod 2m\) with \(c_{\rm site}\) odd, which always pairs an even site with an odd site. A translation by \(s\) sites moves the center to \(c_{\rm site}+2s\), which gives \(m\) different centers, and we take one translate for each center. No two of them share a pair, because the sum of the two site labels of a pair determines the center. By Theorems~B1 and~\ref{S:thm:growing}, the equal-weight superpositions have \(\epsilon_4=\Theta(1/N)\). Every subset of \(o(\sqrt{N\log N})\) spins approaches infinite temperature, while suitable subsets of \(O(\sqrt{N\log N})\) spins detect the pairing pattern.

This is a free-fermion example of the marginal bounds. Every term of the Hamiltonian, including its mirror-symmetric inhomogeneous version, is quadratic in Jordan--Wigner fermions.

\textit{\(XY\) lattice: zero modes.} The type-3 states of Mohapatra, Moudgalya, and Balram give a two-dimensional example \cite[Supplemental Material, Sec.~SII]{Mohapatra2025}. On the periodic \(M\times 2L\) transverse-field \(XY\) lattice with \(M\) and \(L\) even, their reference state pairs \((i,j)\) with \((M+1-i,2L+1-j)\). Its translates give \(ML/2=N/4\) distinct matchings of the form \(\boldsymbol x\mapsto\boldsymbol c-\boldsymbol x\), with components taken modulo the lattice lengths, and we take one translate for each matching. The reflection exchanges even and odd values of the first coordinate, and the two sites of a pair determine \(\boldsymbol c\). Theorem~B1 gives \(\epsilon_4=\Theta(1/N)\) for the equal-weight superposition of these zero modes, and more generally for every superposition whose amplitudes have equal moduli. The same authors also give conditions under which the type-3 states persist in a broader class of nearest-neighbor Hamiltonians \cite[Supplemental Material, Sec.~SII]{Mohapatra2025}.

\textit{\(XY\) lattice: nonintegrability.} Shiraishi and Tasaki proved that, on square tori, the \(XY\) model with \(J_x,J_y\ne0\) in a uniform field has no local conserved quantities other than the Hamiltonian and one-body operators \cite{ShiraishiTasaki2026}. For \(J_x\ne\pm J_y\), no one-body operator other than a multiple of the identity commutes with the Hamiltonian. To see this, take a one-body operator \(\sum_u(a_uX_u+b_uY_u+c_uZ_u)\). In its commutator with the bond term \(J_xX_uX_v+J_yY_uY_v\), the coefficients of the two-body terms are
\begin{equation}
 Z_uX_v:\ J_xb_u,\qquad
 Z_uY_v:\ J_ya_u,\qquad
 Y_uX_v:\ J_yc_v-J_xc_u,\qquad
 X_uY_v:\ J_yc_u-J_xc_v,
\end{equation}
up to nonzero constant factors. The field produces only one-body terms, and all four coefficients must therefore vanish. This gives \(a_u=b_u=0\) and \((J_x^2-J_y^2)c_u=0\), and hence \(c_u=0\).

We conclude that, on square tori whose side is divisible by four, the equal-weight superpositions of the type-3 states are zero modes of a two-body Hamiltonian that is nonintegrable in the sense of the main text, with \(\id\) and the Hamiltonian as its only local conserved quantities. They have \(\epsilon_4=\Theta(1/N)\).

\textit{Relation to \(\mathcal S\).} Neither model belongs to \(\mathcal S\). The terms \(XX\), \(YY\), and \(Z\) of the homogeneous \(XY\) chain are real and reflection symmetric. This chain is therefore even rather than odd under \(\Xi\) in the same site and spin basis, and its branches carry single-spin unitaries \(U_{r,j}\ne\id\). The mechanism of changing partners thus applies beyond the symmetry class \(\mathcal S\).

%\bibliography{references_prl}

%% file: nullity_schematic.tex
\begin{tikzpicture}[x=0.6cm,y=0.6cm,every node/.style={font=\footnotesize}]
  % Excluded by thm:linear, general form Eq. (A2) (drawn first; partly covered by the gray regions)
  \fill[blue!15] (0,0.8) -- (0,3.6) .. controls (2.8,3.5) and (4.6,2.8) .. (4.6,0.8) -- cycle;
  % Gray band: variance bound (local H); gray triangle: thm:log (any two-body H)
  \fill[black!18] (0,0) rectangle (9.6,0.8);
  \fill[black!18] (0,0.8) -- (0,4.6) -- (2.2,0.8) -- cycle;
  % Boundaries
  \draw[thick] (0,0.8) -- (9.6,0.8);
  \draw[thick,blue!70!black] (0,3.6) .. controls (2.8,3.5) and (4.6,2.8) .. (4.6,0.8);
  \draw[thick] (0,4.6) -- (2.2,0.8);
  % Region labels
  \node[font=\scriptsize] at (0.75,1.55) {Thm.~\ref*{thm:log}};
  \node[font=\scriptsize,text=blue!70!black] at (3.2,1.8) {Thm.~\ref*{thm:linear}};
  \node[font=\scriptsize] at (6.8,0.4) {variance bound};
  % Axes
  \draw[->] (0,0) -- (10.4,0);
  \draw[->] (0,0) -- (0,5.5);
  \node at (5.2,-1.05) {stabilizer nullity \(\nu\)};
  \node[above] at (0,5.5) {\(\epsilon_4\)};
  % Previous y-axis label, commented out 2026-12-14:
  % \node[rotate=90] at (-2.15,2.7) {four-spin error \(\epsilon_4\) (log scale)};
  % Ticks
  \draw (0,0) -- (0,-0.12) node[below] {\(0\)};
  \draw (2.2,0) -- (2.2,-0.12) node[below] {\(\log_2N\)};
  \draw (4.6,0) -- (4.6,-0.12) node[below] {\(\propto N\)};
  \draw (9.6,0) -- (9.6,-0.12) node[below] {\(N\)};
  \draw (0,0.8) -- (-0.12,0.8) node[left] {\(\sim1/N\)};
  \draw (0,4.6) -- (-0.12,4.6) node[left] {\(1/2\)};
  % States
  \fill (0,4.95) circle (2.2pt);
  \node[anchor=west] at (0.15,4.95) {stabilizer eigenstates};
  \fill[red!75!black] (9.1,1.05) circle (2.4pt);
  \node[anchor=south east,align=right] at (9.3,1.2) {explicit zero modes\\(Thms.~\ref*{thm:ring}, \ref*{thm:zeromodes})};
\end{tikzpicture}

%% file: matching_schematic.tex
% Fig. 2: mirror pairings on a ring of N=12 spins (m=6 cells, h=2, c_0=1).
% Site angles in degrees, counterclockwise from the x axis (the sites run clockwise from the left):
%   a_j at 180-60j+\dl (black), b_j at 180-60j-\dl (red).
% The product with center c pairs a_j with b_{c-j}. This is the reflection about the line at angle 180-30c,
% so its Bell pairs are parallel chords perpendicular to that line.
\begin{tikzpicture}[
  every node/.style={font=\footnotesize},
  asite/.style={circle,fill=black,inner sep=0pt,minimum size=4.4pt},
  bsite/.style={circle,fill=red!80!black,inner sep=0pt,minimum size=4.4pt},
  ringline/.style={draw=black!22,line width=0.4pt},
  bell/.style={draw=black!50,line width=0.55pt},
  faint/.style={draw=black!15,line width=0.5pt},
  mirror/.style={draw=black!60,line width=0.55pt,dash pattern=on 2.4pt off 1.8pt},
  marked/.style={draw=blue!75!black,line width=1.3pt},
  bond/.style={draw=blue!75!black,line width=1.8pt},
  move/.style={draw=black!80,line width=0.65pt,-stealth,shorten >=2.6pt},
]
  \def\R{1.1}
  \def\dl{15}

  % (a) The three products, with centers c=1,3,5. The chord of a_0 is blue.
  \node[font=\footnotesize\bfseries,anchor=west] at (-1.75,1.75) {(a)};
  \foreach \cen/\x in {1/0,3/3.9,5/7.8} {
    \begin{scope}[shift={(\x,0)}]
      \node at (0,1.75) {$c=\cen$};
      \draw[ringline] (0,0) circle[radius=\R];
      \draw[mirror] ({180-30*\cen}:1.4) -- ({-30*\cen}:1.4);
      \foreach \j in {0,...,5} {
        \pgfmathtruncatemacro{\k}{mod(\cen-\j+6,6)}
        \draw[bell] ({180-60*\j+\dl}:\R) -- ({180-60*\k-\dl}:\R);
      }
      \draw[marked] ({180+\dl}:\R) -- ({180-60*\cen-\dl}:\R);
      \foreach \j in {0,...,5} {
        \node[asite] at ({180-60*\j+\dl}:\R) {};
        \node[bsite] at ({180-60*\j-\dl}:\R) {};
      }
      \node[text=blue!75!black] at ({180+\dl}:1.42) {$a_0$};
      \node[text=blue!75!black] at ({180-60*\cen-\dl}:1.42) {$b_{\cen}$};
    \end{scope}
  }
  \node[font=\scriptsize,text=black!60,anchor=west,rotate=-30] at (-30:1.47) {mirror};

  % (b) Center c=3. The a--b bonds a_j--b_{j+d} and a_i--b_{i+d}, here j=0, d=0, i=c-j-d=3,
  % are mirror images. The arrows move their operators on sublattice b to the Bell partners a_i and a_j.
  \begin{scope}[shift={(12.1,0)}]
    \node[font=\footnotesize\bfseries,anchor=west] at (-1.95,1.75) {(b)};
    \node at (0,1.75) {$c=3$};
    \draw[ringline] (0,0) circle[radius=\R];
    \draw[mirror] (90:1.4) -- (-90:1.4);
    \foreach \j in {1,2,4,5} {
      \pgfmathtruncatemacro{\k}{mod(9-\j,6)}
      \draw[faint] ({180-60*\j+\dl}:\R) -- ({180-60*\k-\dl}:\R);
    }
    \draw[bond] ({180+\dl}:\R) -- ({180-\dl}:\R);
    \draw[bond] ({\dl}:\R) -- ({-\dl}:\R);
    \draw[move] ({180-\dl}:\R) -- ({\dl}:\R);
    \draw[move] ({-\dl}:\R) -- ({180+\dl}:\R);
    \foreach \j in {0,...,5} {
      \node[asite] at ({180-60*\j+\dl}:\R) {};
      \node[bsite] at ({180-60*\j-\dl}:\R) {};
    }
    \node[anchor=north east] at ({180+\dl}:1.18) {$a_j$};
    \node[anchor=south east] at ({180-\dl}:1.18) {$b_{j+d}$};
    \node[anchor=south west] at ({\dl}:1.18) {$a_i$};
    \node[anchor=north west] at ({-\dl}:1.18) {$b_{i+d}$};
    \node[text=blue!75!black,anchor=east] at (-1.2,0) {$C$};
    \node[text=blue!75!black,anchor=west] at (1.2,0) {$-C^{\mathsf T}$};
  \end{scope}
\end{tikzpicture}